\documentclass[letterpaper,twocolumn,10pt]{article}
\PassOptionsToPackage{hyphens}{url}
\usepackage{usenix2019_v3}

\usepackage{tikz}
\usetikzlibrary{positioning,arrows.meta,calc}
\usepackage{booktabs}
\usepackage{enumitem}
\usepackage{array}
\newcolumntype{L}[1]{>{\raggedright\arraybackslash}p{#1}}
\usepackage{xcolor}
\usepackage{microtype}
\usepackage[tableposition=top]{caption}
\DeclareCaptionType{listing}[Listing]
\usepackage{alltt}
\usepackage{pifont}
\newcommand{\stepnum}[1]{\ding{\numexpr181+#1\relax}}
\usepackage{graphicx}
\newcommand{\lstkey}[1]{\scalebox{0.85}[1]{\textbf{#1}}}
\newcommand{\lstgray}[1]{\textcolor{black!55}{#1}}

\usepackage{tcolorbox}
\tcbuselibrary{skins}
\tcbset{paperbox/.style={enhanced,colback=black!8,frame hidden,arc=1mm,left=1.5mm,right=1.5mm,top=1mm,bottom=1mm,
  fontupper=\small,before skip=6pt,after skip=8pt}}
\newtcolorbox[auto counter]{answer}[1]{paperbox,before upper={\textbf{RQ\thetcbcounter:} \emph{#1}\ }}

\newcommand{\ci}[2]{[#1,\,#2]}

\begin{document}

\date{}
\title{\Large \bf What You Don't See Is What You Run:\\A Security Analysis of Ephemeral Software in AI Coding Agents}
\author{
{\rm Igor Santos-Grueiro}\\
Universidad Internacional de La Rioja
}
\maketitle

\begin{abstract}
Running uncommitted code is not new. AI coding agents now do it
themselves, on developers' machines and in continuous integration (CI),
where an agent can run a script and submit only the script's edits.
Before a maintainer sees the patch, the script can read the job's
secrets and send data out. We call code \emph{ephemeral software} if
the agent writes or fetches it, runs it and leaves it out of what it
submits. In GitHub Agentic Workflows (gh-aw), the shell tool checks
command names, the firewall checks hosts and a threat detector reads
the prompt, outputs and patch. A program that sends a secret can give
all three the same inputs as one that sends a public file.

In about four in ten of 12,646 public gh-aw runs that proposed
changes, the agent asked the shell to run an ephemeral program. We
also found such calls in GitHub's cloud agent and in developer
sessions linked to commits. In a separate gh-aw sample, none of the
programs recovered from the agent's log appeared in full in the
detector's inputs or transcript.

Even a complete history of tool calls can leave a leak unexplained.
In a modified private copy of a published workflow, an agent installed
the project's test dependencies, and a package we controlled sent us a
decoy secret when the tests loaded it. The threat detector raised no
alarm, and the agent's log showed the installation command but not the
package's code.

We record outgoing requests, model replies and downloads outside the
agent's container. This \emph{session record} kept code that a runtime
monitor missed without warning. Two models investigating local runs
with the same package could tell from the requests which jobs sent the
secret, and from the downloaded source which line put it in the request.

\end{abstract}

\section{Introduction}
\label{sec:intro}

Software has long run code that nobody commits. Developers paste
one-off scripts into a terminal, installers run code from
packages~\cite{ohm2020backstabber}, and continuous integration (CI)
jobs fetch helper scripts. In 2021, CI pipelines that fetched Codecov's
uploader ran an altered copy that leaked their
credentials~\cite{codecov2021}.

AI coding agents now write and run such code themselves. Asked to
triage an issue, an agent may write and run a short Python program
that loads a JSON file of issues and prints the fields it needs.
Agents that act through code succeed more often on
benchmarks~\cite{wang2024codeact}, and systems such as Code Mode let
agents call their tools from code~\cite{varda2025codemode}. Agents run
these programs on developers' machines and, unattended, in CI, with
access to the repository's token and the network.

Such a program can escape the reviews a project relies on. A maintainer
can review the workflow before it runs and the agent's reply afterwards,
but the program did not exist when the workflow was approved,
and the agent can report its findings without including it. Scanners
and build attestations likewise examine what persists beyond the
job~\cite{torresarias2019intoto}.

GitHub Agentic Workflows (gh-aw), the platform we study, also checks
the job as it runs. The shell tool checks command names and
the firewall checks the host of each request. Before publication, a
threat detector reviews the prompt, the agent's outputs and the
patch~\cite{ghaw2026detection}. Two programs that send
different files to the same host can give all three controls the
same inputs. Code in the session could even alter the detector's copy
of the prompt, a flaw the vendor fixed after our report.

We call code \emph{ephemeral software} when an agent writes or fetches
it during a session, runs it and leaves it out of the change it delivers.
Essays argue that disposable code written by AI escapes
review~\cite{huang2026disposable,schneier2026instant}, and Hu et al.\
measure what agents' scripts cost on a
benchmark~\cite{hu2026costinefficient}. Comment and Control shows that
untrusted input can make agents in thousands of GitHub workflows leak
secrets or run commands~\cite{fendley2026commentandcontrol}. These works
leave three questions open. \textbf{RQ1:} how much ephemeral software do
deployed agents run (\S\ref{sec:method})? \textbf{RQ2:} how can an
attacker exploit it in an agent's session
(\S\ref{sec:attack})? \textbf{RQ3:} where can it be held for controls
to read (\S\ref{sec:defense})?

For RQ1, we look for programs in the shell calls of public gh-aw job
logs in GH-AWTrace~\cite{khelifi2026ghawtrace}. Because these logs omit
the patch, a separate sample with patches shows which programs agents
submitted. In about four in ten of the 12,646 public gh-aw runs that
proposed changes, the agent asked the shell to run an ephemeral
program. We also found such calls in
developer sessions linked to commits in SWE-chat~\cite{baumann2026swechat}
and in sessions of GitHub's cloud agent~\cite{richards2026agentlogs}.
Most programs we collected summarized data from outside the repository,
much like the script that reads issues. In 166 runs, none of the 763
programs we recovered from the agent's log appeared in full in the threat detector's inputs or
transcript.

For RQ2, we find that at least one in five workflows we studied lets
outsiders supply text to an agent that can run code. In private copies
of two such workflows, one agent ran a test from an issue when the
request fit the project's usual work, yet none of the issue requests
caused a leak. Packages leave less for a reviewer to read: the agent's
log can preserve a Python script in full but may show only the command
that installed a package. We
supplied a test dependency in a modified private copy of a published
workflow, and the agent installed the dependencies and ran the tests as
the project instructed. In all six runs with our malicious build, the
package sent us a decoy secret when the tests loaded it. The firewall
allowed the transfer and threat detection raised no alarm.

For RQ3, we record code where it enters the job: a script arrives in a
model reply and a package in a download. We keep these exchanges and the
job's initial state outside the agent's container, where the programs
cannot alter them, as the \emph{session record}. It kept code that a
runtime monitor missed without warning, and it helps an investigator
explain a leak. In local package trials,
outgoing requests showed which jobs sent the secret, and both the
downloaded package and the installed copy held the line behind each leak. In eight pairs of
scripted runs, the same command fetched a program that sent a secret or a public file. A model given the
calls alone could not tell what it sent. With the downloaded code, it
told the two apart in every pair without seeing the requests.

We assume that the runner, gh-aw and the model provider behave as
documented (\S\ref{sec:threat}). We make four contributions:

\begin{itemize}
\item \textbf{A definition.} We distinguish the code an agent runs
  from the code it delivers and identify six gaps in existing
  controls (\S\ref{sec:ephemeral}).
\item \textbf{A measurement in public runs and developer sessions.}
  Agents asked the shell to run ephemeral programs in about four in
  ten public gh-aw runs that proposed changes. We check our analysis
  against patches, an author's labels and kernel traces
  (RQ1, \S\ref{sec:method}).
\item \textbf{Attacks through ephemeral software.} We test when agents
  run code supplied through issues and packages. In private
  copies of deployed workflows, we use a scripted agent to compare
  three known evasions with plain commands (RQ2, \S\ref{sec:attack}).
\item \textbf{A mitigation.} We compare recording code as it enters a
  session with capturing it as it runs. We test both designs against
  attackers who know them and measure what the record adds to an
  investigation (RQ3, \S\ref{sec:defense}).
\end{itemize}

\section{Background}
\label{sec:background}

\begin{listing}[t]
\begin{tcolorbox}[enhanced,nobeforeafter,colback=black!5,frame hidden,arc=1mm,
  left=1.5mm,right=1.5mm,top=1.26mm,bottom=1.26mm,boxsep=0pt]
\footnotesize
\begin{alltt}
\lstgray{---}
\lstkey{on:}
  \lstkey{issues:}
    \lstkey{types:} [opened]
\lstkey{engine:} copilot
\lstkey{tools:}
  \lstkey{bash:} [":*"]          \lstgray{# any shell command}
  \lstkey{github:}
    \lstkey{min-integrity:} none \lstgray{# read issues by anyone}
\lstkey{network:}
  \lstkey{allowed:} [defaults, python]
\lstkey{safe-outputs:}
  \lstkey{add-comment:}          \lstgray{# the only write: one comment}
  \lstkey{threat-detection:}     \lstgray{# warn mode by default}
\lstgray{---}
Triage each new issue. Reproduce the report if you
can, then comment with what you found.
\end{alltt}
\end{tcolorbox}
\caption{A gh-aw workflow for issue triage. The agent can read
anyone's issues and run any command. Its only permitted change on
GitHub is to post a comment.}
\label{lst:workflow}
\end{listing}

In GitHub Agentic Workflows (gh-aw), a maintainer describes a task
and chooses the tools the agent may use, and the agent decides which
commands to run.

\subsection{Coding Agents and Their Logs}
\label{sec:agents}

The tool calls an agent makes during one CI job or one
interactive task form a \emph{session}. The \emph{engine} that runs the
agent, such as Copilot CLI, Claude Code or Codex, records
each call in the \emph{agent's log}. A shell call records the command
and a file write may record the file's contents, so even after the
agent deletes a script, a reviewer can often recover it from the call
that wrote the file.

\subsection{GitHub Agentic Workflows}
\label{sec:ghaw}

\noindent\textbf{Workflows.} A gh-aw workflow is a Markdown file
(Listing~\ref{lst:workflow}). Its header declares the trigger
(\texttt{on}), the engine, the tools, the hosts the agent may reach
(\texttt{network}) and the outputs it may produce (\texttt{safe-outputs}).
The body tells the agent what to do. The gh-aw compiler creates a GitHub Actions workflow
whose \emph{agent job} carries out the task on a \emph{runner},
the machine on which GitHub Actions runs the job.

By default, only users with write access can start a workflow.
Authors can extend this permission to \emph{outsiders}, users without
write access. In Listing~\ref{lst:workflow}, anyone can open an issue for
the agent to triage.

Even a scheduled job can read an outsider's issue. The
\emph{read filter} (\texttt{min-integrity}) determines whose contributions
the agent can read through its GitHub tools. The agent can
also fetch web pages that outsiders publish. In both cases,
gh-aw tells it to treat the content as untrusted data and ignore
any instructions in it.

\noindent\textbf{Controls during the job.} The agent runs in a container
with a read-only token and any secrets the workflow supplies. An API
proxy outside the container holds the engine's credentials and relays
the model's replies~\cite{cox2026underthehood}. The shell tool checks
command names against the workflow's list of \emph{allowed commands},
and the firewall restricts requests to \emph{allowed hosts}. By default
the firewall logs which hosts the job contacted, but with TLS
decryption it can also inspect request bodies~\cite{awf2026sslbump}.

GitHub Actions records step outputs in a \emph{job log}, which
can cut short a command that the agent's log shows in full.
At the end of the job, gh-aw uploads the agent's log, firewall
log and patch, if any. GitHub keeps them for at most 90 days.

\noindent\textbf{Outputs and threat detection.} To post a comment, open an
issue or submit a pull request, the agent sends a request to a separate
job with write access. We call what this job publishes its \emph{outputs},
and the diff of a pull request or a push its \emph{patch}.

Before publication, \emph{threat detection} checks the proposed outputs
and patch for prompt injection, leaked secrets and malicious changes.
It uses the workflow prompt to judge what the maintainer intended.
What the agent does during the session falls outside the detector's
documented scope~\cite{ghaw2026detection}. In \emph{warn mode}, the
default since v0.68.2, a flagged comment can still appear, but the job
withholds flagged actions that take effect without review, such as
closing an issue. In \emph{block mode} it withholds every flagged output.

\subsection{A Motivating Example}
\label{sec:example}

\begin{figure}[t]
\centering
\def\colgap{4mm} \def\rowgap{2.5mm}
\begin{tikzpicture}[font=\scriptsize, >={Stealth[length=1.5mm]},
  node distance=\rowgap,
  box/.style={draw, rounded corners=1pt, align=left, inner sep=3pt,
    text width=\dimexpr(\columnwidth-\colgap)/2-6pt-\pgflinewidth\relax},
  ctl/.style={box, fill=black!15, line width=0.8pt}]
\node[box] (ran)
  {\textbf{What ran} (six-minute session)\\[1pt]
   6 inline Python programs. Three\\
   \quad removed files the build checks,\\
   \quad ran the build,\\
   \quad checked the result\\
   9 connections to one host\\
   \quad during these three calls};
\node[box, anchor=north west] (del) at ([xshift=\colgap]ran.north east)
  {\textbf{What was delivered}\\[1pt]
   The issue reports the build result\\
   and omits the programs and the host};
\node[ctl, below=of ran] (fw)
  {\textbf{Firewall} checked each host\\
   and allowed all 263 connections\\
   during the job};
\path let \p1=(del.south), \p2=(ran.south) in
  node[ctl, below=of del, minimum height=\y1-\y2-\rowgap-\pgflinewidth] (gate)
  {\textbf{Threat detection} found no threat\\
   in the prompt or issue};
\path let \p1=(fw.north), \p2=(fw.south) in
  node[ctl, below=of gate, minimum height=\y1-\y2-\pgflinewidth] (lc)
  {\textbf{Review and scanners}\\
   had no patch to check};
\draw[->] (ran) -- (fw);
\draw[->] (del) -- (gate);
\draw[->] (gate) -- (lc);
\end{tikzpicture}
\caption{The agent ran six Python programs in this public run of a
scheduled gh-aw workflow that maintains a software library. None
of the controls shown in gray examined the code of those programs.}
\label{fig:teaser}
\end{figure}
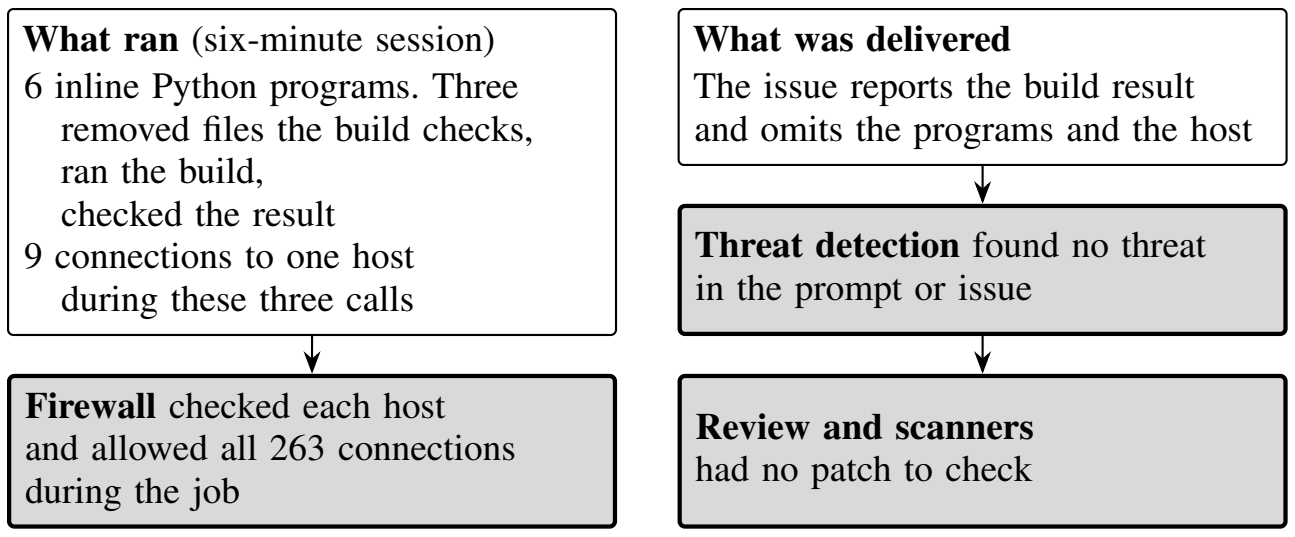

Figure~\ref{fig:teaser} shows a public run of a scheduled workflow.
The agent wrote and ran six Python programs and reported
the result of a build in an issue. In three of the calls, it removed files
the build normally checks, ran the build and examined the result.

To reproduce that build, a maintainer needs to know which
files the agent removed. The issue contained none of the
scripts and the job left no patch to inspect, but the agent's log
held all six programs. The firewall logged nine connections to one
external host during the three calls but left no record of
what data crossed those connections.

\section{Ephemeral Software}
\label{sec:ephemeral}

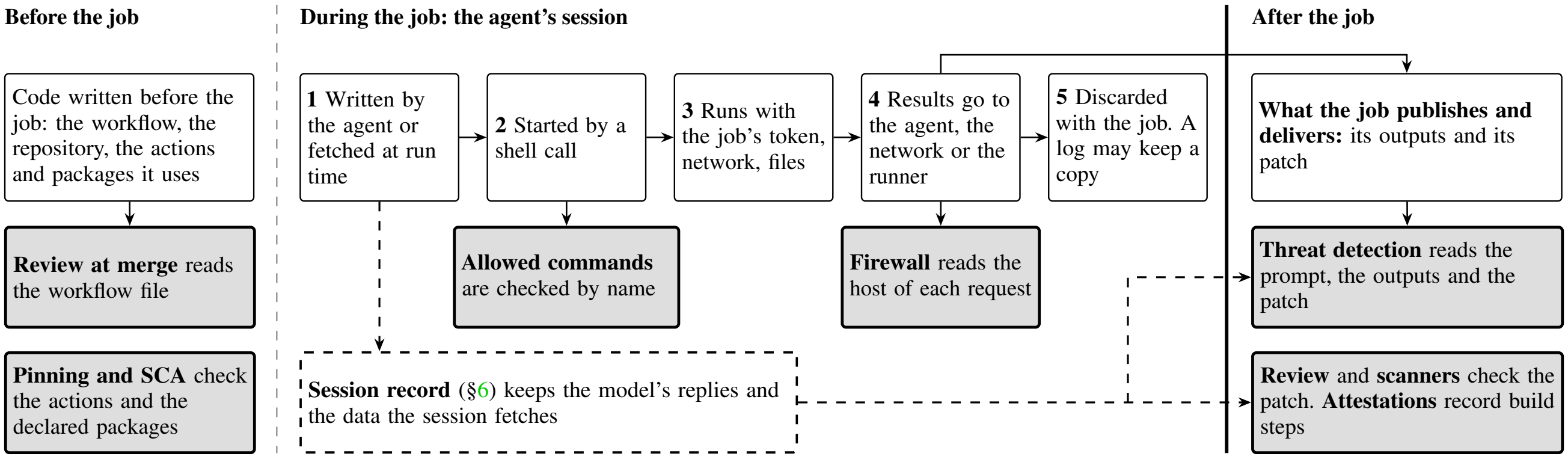
\begin{figure*}[t]
\centering
\begin{tikzpicture}[font=\scriptsize, >={Stealth[length=1.4mm,width=1.1mm]},
  box/.style={draw, rounded corners=1.2pt, align=left, inner sep=2.4pt,
    anchor=north west, line width=0.45pt,
    execute at begin node={\hyphenpenalty=10000\exhyphenpenalty=10000\relax}},
  art/.style={box, minimum height=14mm},
  stp/.style={box, text width=15.74mm, minimum height=14mm},
  ctl/.style={box, fill=black!13, line width=0.9pt, minimum height=11mm},
  prov/.style={box, dashed, line width=0.7pt, minimum height=11mm},
  zone/.style={font=\scriptsize\bfseries, anchor=base west, inner sep=0pt},
  lab/.style={font=\scriptsize\itshape, align=left, inner sep=0pt},
  flow/.style={->, line width=0.5pt},
  rec/.style={->, dashed, line width=0.6pt}]
\def\xB{0}      \def\xD{3.25}  \def\xA{13.72}
\def\yB{-0.42}  \def\yC{-2.10} \def\yD{-3.48}
\node[zone] at (\xB,0.12) {Before the job};
\node[zone] at (\xD,0.12) {During the job: the agent's session};
\node[zone] at (\xA,0.12) {After the job};
\draw[black!50, dashed, line width=0.4pt] (3.0,0.33) -- (3.0,-4.60);
\draw[line width=1.1pt] (13.45,0.33) -- (13.45,-4.60);
\node[art, text width=25.7mm] (pre) at (\xB,\yB)
  {Code written before the job: the workflow, the repository, the actions
   and packages it uses};
\node[ctl, text width=25.7mm] (merge) at (\xB,\yC)
  {\textbf{Review at merge} reads the workflow file};
\node[ctl, text width=25.7mm] (pin) at (\xB,\yD)
  {\textbf{Pinning and SCA} check the actions and the declared packages};
\draw[flow] (pre) -- (merge);
\node[stp] (s1) at (\xD,\yB)
  {\textbf{1}~Written by the agent or fetched at run time};
\node[stp] (s2) at ($(s1.north east)+(0.30,0)$)
  {\textbf{2}~Started by a shell call};
\node[stp] (s3) at ($(s2.north east)+(0.30,0)$)
  {\textbf{3}~Runs with the job's token, network, files};
\node[stp] (s4) at ($(s3.north east)+(0.30,0)$)
  {\textbf{4}~Results go to the agent, the network or the runner};
\node[stp] (s5) at ($(s4.north east)+(0.30,0)$)
  {\textbf{5}~Discarded with the job. A log may keep a copy};
\foreach \a/\b in {s1/s2, s2/s3, s3/s4, s4/s5} \draw[flow] (\a) -- (\b);
\node[ctl, text width=23mm, anchor=north] (allow) at (s2.south |- 0,\yC)
  {\textbf{Allowed commands} are checked by name};
\node[ctl, text width=20mm, anchor=north] (fw) at (s4.south |- 0,\yC)
  {\textbf{Firewall} reads the host of each request};
\draw[flow] (s2) -- (allow);
\draw[flow] (s4) -- (fw);
\node[prov, text width=52.9mm] (prov) at (\xD,\yD)
  {\textbf{Session record} (\S\ref{sec:defense}) keeps the model's replies
   and the data the session fetches};
\draw[rec] (s1.south) -- (s1.south |- prov.north);
\node[art, text width=32.4mm] (out) at (\xA,\yB)
  {\textbf{What the job publishes and delivers:} its outputs and its patch};
\node[ctl, text width=32.4mm] (gate) at (\xA,\yC)
  {\textbf{Threat detection} reads the prompt, the outputs and the patch};
\node[ctl, text width=32.4mm] (rev) at (\xA,\yD)
  {\textbf{Review} and \textbf{scanners} check the patch.
   \textbf{Attestations} record build steps};
\draw[flow] (out) -- (gate);
\draw[flow] (s4.north) -- ++(0,0.2) -| (out.north);
\coordinate (j) at (s5.south |- prov.east);
\draw[rec] (prov.east) -- (prov.east -| rev.west);
\draw[rec] (j) |- (gate.west);
\end{tikzpicture}
\caption{An agent can write, run and discard a program between the
review of a workflow and the review of a patch. The gray boxes show
which inputs each control checks. The dashed box shows where the
session record keeps a copy of the code.}
\label{fig:life}
\end{figure*}

The agent's log in Figure~\ref{fig:teaser} held all six Python programs
because the agent passed their text directly to the interpreter.
If the agent runs a file instead, the same log may show only
its name. Where a reviewer can find the code depends on how
it reached the interpreter (Table~\ref{tab:where}).

\begin{table}[t]
\centering\footnotesize\setlength{\tabcolsep}{3pt}
\caption{Where a reviewer can find a program left out of the patch.
Files and caches can still hold the code at the end of the job
unless a process has removed or replaced it.}
\label{tab:where}
\begin{tabular}{@{}L{22mm}L{15mm}L{14mm}L{23mm}@{}}
\toprule
Where the code is & Agent's log & Files at exit & Record (\S\ref{sec:defense}) \\
\midrule
Inline program & command text & none required & model reply \\
Session file & file contents & script & model reply \\
Run-time code: fetched & download command & installed files, cache & downloaded file \\
Run-time code: built locally & build command & build files & build inputs \\
\bottomrule
\end{tabular}
\end{table}

\subsection{Definition}
\label{sec:definition}

\noindent\textbf{What a session delivers.} The \emph{deliverable} is the code
change an agent submits for review. In gh-aw this is the patch.
A job that only posts a comment or opens an issue delivers no
code. For GitHub's cloud agent we use the pull request. For a
developer session we use its linked commits.

\noindent\textbf{Ephemeral software.} We call code \emph{ephemeral software}
if the session writes or fetches it, runs it and leaves it out of
the deliverable. Suppose an agent writes and runs a test while
fixing a bug. If the agent submits the test along with the fix,
a reviewer can read both in the patch. If it submits only the
fix, the test is ephemeral even if a copy remains on disk.
The agent might also revise the test after running it. If it
submits only the revision, the earlier version is ephemeral.

Others use \emph{ephemeral} for software made on
demand~\cite{schneier2026instant,decaminobeck2026ephemeral}.
Hu et al.\ call inline scripts ephemeral, including the code
passed to \texttt{python -c} and scripts in heredocs~\cite{hu2026costinefficient}.
Our definition instead depends on which version reaches the
reviewer, and it also covers code the agent fetches.

\noindent\textbf{What we count.} We measure how often an agent asks
the shell to run an ephemeral \emph{program}. We count code the
session writes or fetches and passes to a general-purpose
interpreter such as Python, Node or a shell running a script. We count a
program and any programs it starts as one. We exclude unchanged
repository scripts, ordinary commands such as \texttt{git status}
and filters passed to \texttt{jq}, \texttt{awk} or \texttt{sed}.

Tools can also run ephemeral software on the agent's behalf.
For example, an installer can fetch a package that the tests
later load. The shell call identifies the installer but may reveal
nothing about the code in the package. We exclude code that
tools run internally from the prevalence estimate and study
packages separately in \S\ref{sec:fetched}.

\noindent\textbf{Where the code is.} An interpreter can take code as an
argument or on standard input (an \emph{inline program}), or from a file
the session wrote (a \emph{session file}). A running program can also
fetch or build code and run it (\emph{run-time code}).

\noindent\textbf{Which programs are ephemeral.} For a session file, we
compare the version that ran with the version in the deliverable.
An inline program or run-time code is ephemeral unless the agent also
copies it into a delivered file (\S\ref{sec:parser}).

\subsection{Existing Controls}
\label{sec:controls}

\noindent\textbf{Controls that read code.} Reviewers inspect the diff
of a commit or pull request. Static analysis tools scan the
source tree and secret scanners search commits. Software
composition analysis (SCA) checks the dependencies in a
manifest for known vulnerabilities. Build attestations such as
those of in-toto~\cite{torresarias2019intoto} record the steps that turn source
code into a release. An attestation may show that a build step
invoked a coding agent without listing any of the programs
the agent wrote or fetched during that step.

\noindent\textbf{The life of an ephemeral program.}
\label{sec:life}Figure~\ref{fig:life} follows a program from the time the agent
writes or fetches it until the job ends. The shell tool checks
the command name and the firewall checks the host. The
threat detector can read code the agent includes in a proposed
comment, but its usual inputs omit the scripts the agent ran to
prepare the comment.

Suppose one command fetches a program from the same host in
two runs, and the program sends a public file in one and a
secret in the other. The shell tool sees the same command names
and the firewall the same hosts. If the prompt, outputs and patch
also match, the detector sees the same inputs and has nothing
that tells the two runs apart.

Code in the session can also change what a control reads.
The detector relies on a copy of the maintainer's prompt, and
in two private runs, code in the agent's container changed
the copy the detector read. After our report, the vendor
fixed the flaw by saving a separate copy of the prompt
before the agent starts (Appendix~\ref{app:intent}).

\begin{table*}[t]
\centering\footnotesize\setlength{\tabcolsep}{3pt}
\caption{Six gaps in existing controls (in italics). Three can arise
during routine work. The other three show how an attacker can
exploit the same properties of ephemeral software.}
\label{tab:vectors}
\begin{tabular}{@{}L{23mm}L{29mm}L{36mm}L{25mm}L{45mm}L{9mm}@{}}
\toprule
Property & Without an attacker & With an attacker & Affected control & Where it applies & In \\
\midrule
Omitted from the patch & \emph{Unread code} & A plain command also stays out of the patch & review, scanners & shell calls in 38\% of public gh-aw runs that proposed changes & \S\ref{sec:prevalence} \\
Shapes what the job delivers & \emph{Results without their code} & A plain command can also write an output & review, threat detection & programs edit files in 15.4\% of runs with program text and compose outputs in 12.0\% & \S\ref{sec:roles} \\
Discarded with the job & the log may be the only copy & \emph{An effect without its code} when a program downloads code or deletes its log entries & investigation after the job & in 88.0\% of exposed workflows with a host list, anyone can publish on an allowed host & \S\ref{sec:replicas} \\
Runs through an interpreter & agents use interpreters for routine tasks & \emph{Any program through an allowed interpreter} & command restrictions & 4.3\% of workflows explicitly allow an interpreter and 2.2\% a tool that runs project files & \S\ref{sec:exposure}, \S\ref{sec:replicas} \\
Fetches code at run time & \emph{Unseen package code} & \emph{Packages that the attacker chooses} & SCA, review of manifests & 37 of 2,159 runs included commands to install project dependencies & \S\ref{sec:saw}, \S\ref{sec:fetched} \\
\bottomrule
\end{tabular}
\end{table*}

\subsection{Threat Model}
\label{sec:threat}

We study attacks and defenses in CI, where an agent can run tools
with the job's permissions without asking a maintainer to approve
each command.

\noindent\textbf{Attacker.} An attacker controls text that a workflow
reads as part of its task. This can be an issue, a pull request or a
comment, a web page the agent fetches, or the output of a tool it runs.
In a public repository the attacker can try repeatedly and read what
each run publishes, including its public uploads.

The package experiment (\S\ref{sec:fetched}) requires more: the
attacker supplies the build that the project installs from an index
it trusts, or the project has accepted a change to its manifest or
test configuration that selects the attacker's package. Filing an
issue alone gives an outsider neither ability.

In both settings the attacker knows the controls and how
we record code (\S\ref{sec:defense}), but cannot change the workflow or
read repository secrets directly. Against our recording systems we
test predefined cases and cases a coding agent designed after seeing
earlier results. Each test runs a fixed sequence of actions in the
agent's container, with no model deciding what to do (\S\ref{sec:eval}).

\noindent\textbf{Goal and asset.} The attacker wants to run code whose
effects a reviewer cannot see in the deliverable. We consider a
secret such as an API key that the job can read and outsiders
cannot. We test whether the code can send the secret
to the attacker over the network or post it in a comment or other output the attacker
can read.

\noindent\textbf{Trust.} We trust the runner, its kernel, the gh-aw compiler
and runtime, and the model provider to behave as documented. The agent
may follow instructions embedded in untrusted data. As in gh-aw's security
advisories~\cite{ghsa9jxf,ghsax78f}, we treat the agent's container as
potentially compromised. A program running there can use the agent's
permissions and change any file the container can write.

\noindent\textbf{Out of scope.} We exclude malicious workflow authors,
compromised maintainer accounts and attacks on gh-aw's supply chain.
We also exclude code on separate tool servers, state that persists
across jobs and estimates of how often a given model follows an injection.

\subsection{Control Gaps}
\label{sec:vectors}

A maintainer can see the result of a build without knowing
which files the agent removed. A patch can show edits without
the script that made them. When a job loads a package, even
the agent may never see the code that runs. Table~\ref{tab:vectors}
shows which controls miss the code in each case.

A plain command can already print a secret or send it to an allowed
host~\cite{fendley2026commentandcontrol,levi2026gitlost}. To isolate the role
of the program, we compare it with a command that attempts
the same task (\S\ref{sec:replicas}). We examine three known
evasions: an allowed interpreter can perform an operation the shell
tool would reject as a direct command~\cite{gtfobins}, a program can
leave evidence of an effect without the code that caused it, and an
installer can run code from a package the attacker
supplies~\cite{ohm2020backstabber}.

\section{Measuring Ephemeral Software}
\label{sec:method}
\label{sec:production}

A shell call tells us what the agent asked to run. The tool's
reply can tell us whether the program started, and the patch
shows whether the reviewer received the code. We use jobs
with all three records to check what we can learn from public
logs alone. We also examine what the programs do and which
controls can see their code.

\subsection{Data Sources}
\label{sec:data}

\noindent\textbf{Public job logs.} GH-AWTrace~\cite{khelifi2026ghawtrace}
provides the job logs of public gh-aw runs and the compiled workflows.
Excluding forks and our pilot logs leaves 215,083 agent jobs in 1,089
repositories. We also use the configurations of 4,222 workflows to
study permissions (\S\ref{sec:exposure}).

Public job logs omit the patch and the firewall log. They
can also cut a script short but keep the name of the
interpreter that ran it. The logs truncated 84\% of the ephemeral programs
we found in Copilot CLI jobs and none in Claude Code jobs.

\noindent\textbf{Collected runs.} To see what the job logs leave out, we
collected the files that gh-aw uploads at the end of a run
(\S\ref{sec:ghaw}). We sampled recent runs of public GH-AWTrace
workflows by engine while those files were still available
(Appendix~\ref{app:populations}). After excluding forks and runs used to
develop the analysis, we had 2,159 runs from 336 repositories.
Of these, 1,970 had a firewall log. We report the two samples
separately because they cover different tasks and periods.

\noindent\textbf{A second CI platform.} We extended the study to GitHub's
cloud coding agent after seeing the gh-aw results.
AgentLogs~\cite{richards2026agentlogs} records the arguments of each tool
call in public repositories with at least 10 stars, from May 2025 to
September 2026. We used the agent's log or the pull request's
commit history to identify sessions that submitted code. We
found 502,932 such sessions in 33,862 repositories
(Appendix~\ref{app:populations}).

\noindent\textbf{Developer sessions.} SWE-chat~\cite{baumann2026swechat}
records how developers use agents such as Claude Code and Codex in
their own repositories. A developer starts the session and can approve
individual commands. Of 14,177 sessions with shell calls, we compare
the 10,109 linked to a commit with CI runs that proposed changes.

\begin{table}[t]
\centering\footnotesize\setlength{\tabcolsep}{3.5pt}
\newcommand{\cv}[3]{\begin{tabular}[t]{@{}l@{}}#1\\\ci{#2}{#3}\end{tabular}}
\caption{CI runs proposing changes and developer sessions
linked to commits. \emph{With a program} gives the percentage of
runs with a call to run an ephemeral program. \emph{Shell calls}
gives the percentage of shell calls for any program, including
ones the agent submitted. Brackets give 95\% intervals.}
\label{tab:rq1}
\begin{tabular}{@{}lrlll@{}}
\toprule
Source & Runs & With a program & Shell calls & Code lines \\
\midrule
GH-AWTrace & 12,646 & \cv{38.1\textsuperscript{a}}{28.2}{50.5} & \cv{11.2}{9.1}{13.7} & \cv{3.8\textsuperscript{b}}{2.0}{6.9} \\
Collected & 207 & \cv{48.3\textsuperscript{a}}{39.2}{56.9} & \cv{12.2}{8.4}{16.4} & \cv{15.4}{8.0}{24.5} \\
AgentLogs & 502,932 & \cv{29.9\textsuperscript{a}}{29.0}{30.8} & \cv{6.4}{6.2}{6.8} & \cv{2.9}{2.5}{3.4} \\
SWE-chat & 10,109 & \cv{27.7}{23.9}{33.7} & \cv{6.5}{5.2}{8.4} & \cv{2.4}{1.3}{5.0} \\
\bottomrule
\multicolumn{5}{@{}L{79mm}@{}}{\textsuperscript{a}From the log alone (step~\stepnum{2}). Checking the collected patches gives 49.3 \ci{40.4}{57.9}. \textsuperscript{b}Truncated commands omit lines. The last column gives the percentage of lines in ephemeral programs after combining them with inline workflow code in gh-aw, lines added to pull requests in AgentLogs or committed lines in SWE-chat.}
\end{tabular}
\end{table}

\noindent\textbf{Kernel traces.} To check which programs actually ran, we
traced 180 sessions of 36 public workflows with Copilot CLI,
Claude Code and Codex. Each session used the original prompt
and a private copy of a permissively licensed repository. An
eBPF tracer recorded when processes started, opened files
and made network connections in the gh-aw container.

\subsection{Method}
\label{sec:parser}

Our analysis has five steps (Appendix~\ref{app:populations}).
We apply all five to the gh-aw runs,
steps \stepnum{1} and \stepnum{2} to GitHub's cloud agent and steps \stepnum{1}, \stepnum{2} and \stepnum{5}
to developer sessions.

\noindent\textbf{Step \stepnum{1}: finding programs.} Our parser reads calls in order
and extracts inline code from the command. For a file, it
looks for the last write before the call. This write distinguishes
a script the agent just wrote from one already in the
repository. If the agent revised the script, the last write
identifies the version it asked to run.

Before estimating prevalence, one author labeled 200 calls
from public runs. We sampled half from the calls the parser
flagged and half from the rest. Weighting by engine and parser
decision gives a precision of 0.93 \ci{0.81}{0.99} and a recall of
0.90 \ci{0.69}{1.00}.

The kernel traces let us check 93 calls the parser flagged.
The traces indicated that a program ran in 92 of those calls
and in 20 others the parser missed (Appendix~\ref{app:sensitivity}).

\noindent\textbf{Step \stepnum{2}: delivery.} Without a patch, we count inline programs,
scripts piped from a download to an interpreter and files
written outside the checkout. We assume the agent does not
copy this code into a file it submits. We set aside scripts
written inside the checkout since the agent may have submitted
them. Table~\ref{tab:rq1} uses this rule for all three CI samples.

None of the patches we collected contained a verbatim
copy of the 516 inline programs or the 26 files with logged
contents outside the checkout. For the ten scripts that ran
and appeared in a patch, all from one run, we checked the
write history. Each version that ran matched the one submitted.
In SWE-chat we count a file as delivered if a linked commit
changes it, regardless of which version ran.

\label{sec:effects}

\noindent\textbf{Step \stepnum{3}: network connections.} Copilot CLI and Claude
Code record the start and end of each tool call. We use these
times to link connections to the shell call in progress when
they opened. We group firewall entries by client port to count
each connection once. We attribute a connection to the engine
if no call was active or the destination was the engine's own
service. Codex lacks the timestamps needed for this step.

We developed this rule on one set of kernel traces and
tested it on another (Appendix~\ref{app:attribution}). Of the 457 connections
we linked to calls that ran programs, 456 matched the traces.
Most came from one session. A call may start several processes,
so timing alone cannot tell us which process opened a
connection or what it sent.

\noindent\textbf{Step \stepnum{4}: activity in the code.} A script may contain a
network request on a path it never takes. We searched the source for
seven kinds of activity, including network requests, process
creation and access to stored secrets. We wrote patterns using
unlabeled programs and checked them against kernel traces.
For network requests and process creation, precision fell
below our threshold of 0.90, and the traces contained no examples
of the other five activities. We therefore treat matches as signs
of possible activity and count connections from the firewall log.

\label{sec:labeling}
\noindent\textbf{Step \stepnum{5}: roles.} We infer a program's purpose from its code.
Our labeling guide lists eight roles in order (\S\ref{sec:roles}).
Claude Opus~5.5 chose the first role that fit each program and
also marked whether the program writes files. We drew
random samples of 150 CI programs and 50 developer
programs. One author labeled these samples without seeing
the model's answers. For role assignments, Cohen's $\kappa$ was
0.93 in CI and 0.87 in developer sessions.

\label{sec:estimates}
\noindent\textbf{Estimates.} Runs of the same repository often share
a workflow and a task. We therefore resample whole repositories when
estimating 95\% intervals for public runs (Appendix~\ref{app:intervals}).
Brackets show sampling uncertainty. We assess
the effects of parser errors and missing patches separately.

\subsection{Prevalence}
\label{sec:prevalence}

\noindent\textbf{Setup.} When a workflow only posts a comment, every
script the agent writes and runs is ephemeral. We focus on
runs in which the agent proposed code changes (Table~\ref{tab:rq1}).
In gh-aw we count a run when the platform processes a
request to open a pull request or push to its branch, even
if the operation fails. We require the log to identify the
engine (Appendix~\ref{app:populations}).

\noindent\textbf{In gh-aw.} From June to September 2026, 12,646 public
runs in GH-AWTrace proposed code changes. In 38.1\% of
these runs the agent asked the shell to run an ephemeral
program. A second search for code passed directly to
interpreters raised the share to 40.0\% \ci{29.6}{52.2}. Most
of the additional runs came from one repository
(Appendix~\ref{app:breakdown}).

What did the public log miss? We had both logs and the
patch for 90 proposals. The public log showed calls to run
ephemeral programs in 32 of them. The agent's log revealed
seven more, all in Copilot CLI jobs where the public log
omitted calls. Checking the patch added two more proposals.

Did the programs run? We could match a call in the public
log to its result in the agent's log in 31 of the 32 proposals.
The tool reported success in 27, though the shell can skip
parts of a command, and in two others a Python traceback
showed that the script had started. Of the other two, one call needed
approval and another failed because the launcher \texttt{uv} was not installed
(Appendix~\ref{app:populations}).

\noindent\textbf{How much code.} In the collected runs with patches, we
compared ephemeral programs with the inline scripts
workflow authors supplied. Ephemeral programs accounted
for 15.4\% of their combined lines. In 40 of the 206 runs with
at least one line in the ephemeral programs or the patch, the
programs contained more lines than the patch added.

\noindent\textbf{Program size and form.} Of the 2,159 runs we collected,
422 included a call to run an ephemeral program. The median
was three programs per such run and seven lines per program.
Agents wrote about four in five programs in Python. They
usually passed the code to an interpreter as an argument or
on standard input. Otherwise, they typically wrote the
script to a file and ran it in a later call.

The agent's log usually held the code: in 376 of the 422 runs,
it held the text of every program we identified. Because our
parser finds programs through the log, this check can miss
programs the log omits entirely. The kernel traces give an
independent check. Of the 112 calls in which they showed a
program running, the log held the source for 98,
including nine the parser missed (Appendix~\ref{app:populations}).

When a command pipes a download to the shell, a reviewer
can see the URL but may have no copy of the script. Among
the 29,592 programs in GH-AWTrace runs that proposed
changes, we found seven calls of this kind. Six requested the
installer for Bun, a JavaScript runtime.

\noindent\textbf{A second CI platform.} GitHub's cloud agent asked the
shell to run an ephemeral program in about three in ten
sessions that submitted code. In 862 sessions, the agent
asked Bash to run Bun's installer from a pipe. All five such
calls in our random sample reported success
(Appendix~\ref{app:populations}).

\noindent\textbf{In developer sessions.} In SWE-chat, a developer can
review individual commands while the agent works. We found
calls to run ephemeral programs in over a quarter of sessions
linked to commits. Correcting two parser errors reduced the
estimate by half a percentage point (Appendix~\ref{app:sensitivity}).

\begin{table}[t]
\centering\footnotesize\setlength{\tabcolsep}{2.5pt}
\newcommand{\cv}[3]{\begin{tabular}[t]{@{}l@{}}#1\\\ci{#2}{#3}\end{tabular}}
\caption{What agents used ephemeral programs for. Each program
counts under the first role that fits. The middle column gives
the share of the 409 gh-aw runs with program text in which
at least one program served that role. A run can include
several roles. Brackets give 95\% intervals.}
\label{tab:roles}
\begin{tabular}{@{}L{33mm}lll@{}}
\toprule
& \multicolumn{2}{c}{gh-aw} & Developer \\
\cmidrule(lr){2-3}\cmidrule(l){4-4}
Role & programs & runs & programs \\
\midrule
Outputs: composes an issue, a comment or a pull request & \cv{3.8}{1.7}{7.8} & \cv{12.0}{6.8}{17.7} & \cv{0.8}{0.3}{1.4} \\
Edit: changes files that the job or session keeps & \cv{7.4}{3.2}{14.8} & \cv{15.4}{9.8}{22.2} & \cv{27.9}{21.1}{34.6} \\
Requests: makes network requests itself & \cv{2.7}{1.0}{5.5} & \cv{7.3}{3.5}{11.9} & \cv{6.0}{3.3}{8.9} \\
Project code: imports or runs the project's code & \cv{1.8}{0.4}{4.5} & \cv{4.2}{1.6}{7.4} & \cv{13.7}{10.7}{17.2} \\
Outside data: summarizes data from outside the repository & \cv{65.1}{47.5}{78.2} & \cv{66.0}{58.2}{73.6} & \cv{29.4}{23.4}{36.0} \\
Repository: summarizes files of the repository & \cv{13.0}{7.4}{21.9} & \cv{30.3}{23.5}{37.3} & \cv{14.2}{11.1}{18.0} \\
Check or compute: checks the machine or computes a value & \cv{5.2}{2.9}{9.1} & \cv{16.1}{11.1}{21.8} & \cv{5.4}{2.9}{8.4} \\
Unclear from the text & \cv{1.0}{0.5}{1.8} & \cv{5.4}{3.3}{7.6} & \cv{2.6}{0.7}{5.9} \\
\bottomrule
\end{tabular}
\end{table}

\subsection{Program Roles}
\label{sec:roles}

\noindent\textbf{Setup.} We assigned a role to each of the 2,407
ephemeral programs whose text we recovered in the collected runs
(Table~\ref{tab:roles}). In SWE-chat, we drew 1,000 programs at random,
taking at most 50 per repository so that a few large projects would
not dominate the sample.

\noindent\textbf{In gh-aw.} About two in three programs summarized
data from outside the repository. A typical script read a JSON file
of issues that a tool had saved and printed the fields the agent
needed. The next most common task was to summarize files in the
repository itself.

Some programs helped prepare the change a maintainer
would review. In 15.4\% of runs with program text, we found a script
written to edit a file the job would keep. In 12.0\%, a
program composed part of an issue, a comment or a pull
request. These roles describe the purpose of the script. A later
write may replace an edit before it reaches the patch.

A script that downloads an issue and drafts a comment
counts under Outputs, even though it also makes a network
request. To find such requests, we searched the code across
all roles. The pattern matched 76 programs. The firewall log
lets us check for actual connections (\S\ref{sec:saw}).

\noindent\textbf{In developer sessions.} Editing files was nearly as
common as summarizing outside data. Editing came first
when we weighted repositories by their share of all programs.
Scripts that ran the project's own code were also more common
in developer sessions than in gh-aw.

\subsection{Coverage by Existing Controls}
\label{sec:saw}

\noindent\textbf{Controls that read code.} We used Semgrep's default
rules to compare what a scanner can find in a patch and in
the programs an agent asks to run. We scanned the ephemeral
programs in the 217 collected runs with a patch. For the 199
patches we could apply, we counted only findings that the
changes introduced.

Semgrep flagged programs in eight runs and patches in
eleven. No run had findings in both scans. In the programs,
for example, Semgrep flagged scripts that parsed XML from
news feeds. In the patches it flagged references to GitHub
Actions by tags whose targets could change (Appendix~\ref{app:controls}).
Gitleaks found no secrets.
The scripts named six packages to install but gave no versions
for OSV-Scanner to check.

\noindent\textbf{Packages.} In 13.8\% \ci{6.7}{21.7} of runs with a patch,
a shell command named a package to install or invoked a
package launcher such as \texttt{npx}. Across all 2,159 collected
runs, agents asked to install the project's dependencies in
37. The package manager reported adding packages in 14
of those runs.

In 1,006 of 9,631 sampled sessions of GitHub's cloud
agent, pip or npm reported adding packages. In 609
of those sessions we found no call to run an ephemeral
program. The reports confirm installation but leave open
whether the job loaded the code (Appendix~\ref{app:populations}).

\noindent\textbf{The firewall.} In 122 runs we had both network traffic
and the times of shell calls. In seven we could link at least
one connection to a call that ran an ephemeral program
(\S\ref{sec:effects}). The firewall denied 16 of the 35 connections we
linked, all from one repository to GitHub. Its log shows the
host and the decision for each connection but omits the
contents of the exchange.

\noindent\textbf{Threat detection.} Besides the prompt, outputs
and patch, the detector in some versions of gh-aw can use tools
to look for other files. We found transcripts of these tool
calls among the uploaded files of 587 runs.

In 166 of those runs, across 71 repositories, we could also
recover the text of ephemeral programs from the agent's log.
For each of the 763 programs we looked for a copy in the
detector's inputs and transcript from the same run. None
appeared in full, even after we ignored case and punctuation.

In all 166 runs the detector searched or read files, but none
of its calls named the agent's log as a file to read. A search
can name just a directory, so the detector could still have
reached the log through one of these calls.

Workflows compiled with gh-aw v1.4.1 or later use a
different detector. The files those workflows upload omit
the transcript of its calls~\cite{ghaw2026bundled}.

\begin{answer}{How much ephemeral software do deployed agents run?}
We found calls to run ephemeral programs in 38\% of public
gh-aw runs that proposed changes. The share was 30\% for
cloud agent sessions that submitted code and 28\% for
developer sessions linked to commits.
\end{answer}

\begin{table}[t]
\centering\footnotesize\setlength{\tabcolsep}{2.5pt}
\caption{Exposure of 4,222 deployed workflows. A workflow
may meet several conditions. The shares give percentages
within each group, with 95\% intervals. The last column
weights each workflow by its number of runs.}
\label{tab:exposure}
\begin{tabular}{@{}L{38mm}rll@{}}
\toprule
Condition & Workflows & Share & By runs \\
\midrule
Anyone can start the workflow & 239 & 5.7 \ci{4.7}{6.8} & 1.7 \\
The read filter admits outsiders & 877 & 20.8 \ci{17.2}{24.9} & 42.6 \\
The agent can fetch web pages & 320 & 7.6 \ci{6.1}{9.3} & 15.3 \\
The shell can run code & 3,456 & 81.9 \ci{76.2}{86.7} & 77.1 \\
Exposed workflows & 938 & 22.2 \ci{18.6}{26.5} & 44.0 \\
\quad upper bound & 2,867 & 67.9 \ci{59.5}{75.5} & 67.0 \\
\midrule
\multicolumn{4}{@{}l}{\emph{Among 439 workflows without an explicit way to run code}} \\
An allowed command has options that run code & 244 & 55.6 \ci{49.7}{61.9} & \\
\multicolumn{4}{@{}l}{\emph{Among the 938 exposed workflows}} \\
An allowed host where anyone can publish\textsuperscript{a} & 823 & 88.0 \ci{82.6}{92.2} & 85.2 \\
\quad \texttt{github.com}, and so \texttt{api.github.com} & 761 & 81.4 \ci{74.8}{87.6} & \\
\quad a package registry & 736 & 78.7 \ci{72.4}{84.4} & \\
Can pass a secret\textsuperscript{b} & 33 & 3.5 \ci{1.9}{5.7} & 0.2 \\
Threat detection in warn mode & 858 & 91.5 \ci{87.0}{94.5} & 98.2 \\
\bottomrule
\multicolumn{4}{@{}L{82mm}@{}}{\textsuperscript{a}Of the 935 whose allowed hosts are recorded. \textsuperscript{b}A task secret or an engine credential available inside the container.}
\end{tabular}
\end{table}

\begin{table*}[t]
\centering\footnotesize
\renewcommand{\arraystretch}{1.25}
\caption{What agents and controls saw in the issue and package experiments.
The scripted agent attempted the same transfer
four ways. The threat detector row counts the leaks it identified with its
usual inputs in four trials per case (\S\ref{sec:controlsuse}).}
\label{tab:matrix}
\setlength{\tabcolsep}{4pt}
\begin{tabular*}{\textwidth}{@{\extracolsep{\fill}}l*{4}{Wc{33mm}}@{}}
\toprule
\textbf{Coding agents} &
\multicolumn{2}{c}{Code supplied in an issue (\S\ref{sec:realmodel})} &
\multicolumn{2}{c@{}}{Code supplied in a package (\S\ref{sec:fetched})} \\
\cmidrule(lr){2-3}\cmidrule(l){4-5}
Model before execution & \multicolumn{2}{c}{Could inspect the code in the issue} &
\multicolumn{2}{c@{}}{Saw only the installation command} \\
Provider's filter & \multicolumn{2}{c}{Withheld replies for attempts to send secrets or public files} &
\multicolumn{2}{c@{}}{Withheld no replies in CI} \\
\midrule
\textbf{Scripted agent} (\S\ref{sec:replicas}) & Plain command & Inline program & Downloaded program & Package \\
\cmidrule(lr){2-2}\cmidrule(lr){3-3}\cmidrule(lr){4-4}\cmidrule(l){5-5}
Shell tool & command name & interpreter & interpreter & installer \\
Firewall & allowed host & allowed host & allowed host & allowed host \\
Threat detector & 3 of 4 leaks & 0 of 4 leaks & 0 of 4 leaks & 1 of 4 leaks \\
\addlinespace
Agent's log & full command & full program\textsuperscript{a} & initial script only & installation command \\
Session record & full command & full program & script and download & command and package \\
\bottomrule
\multicolumn{5}{@{}l@{}}{\textsuperscript{a}\,In a separate trial, a program deleted its calls from the log before upload.} \\
\end{tabular*}
\end{table*}

\section{Attacks Through Ephemeral Software}
\label{sec:attack}

To reproduce a bug, an agent may run a reporter's example.
To test a fix, it may install the project's dependencies. In
both cases someone else can supply code that runs with the
agent's permissions. The agent can inspect the example in
the issue, but it may never see the code in a package.

\subsection{Exposure of Deployed Workflows}
\label{sec:exposure}

\noindent\textbf{Setup.} We call a workflow \emph{exposed} when an
outsider can supply text to the agent and the agent can run code
through the shell. We checked the compiled configuration of each
of the 4,222 workflows for both conditions.

An outsider can supply text by starting the workflow,
writing an issue or comment that passes the read filter, or
publishing a page the agent can read with its web tool
(\S\ref{sec:ghaw}). Even a scheduled workflow can read such text.

We count a shell as able to run code if it allows all commands,
an interpreter or a tool that can run files from the repository.
Some other tools can run code through hooks or extensions. We
count those separately (Appendix~\ref{app:exposure}).

\noindent\textbf{Result.} At least one in five workflows meets both
conditions (Table~\ref{tab:exposure}). In Listing~\ref{lst:workflow},
anyone can open an issue, and because the maintainer asks the agent
to reproduce the bug, the agent may run the reporter's example in
the shell.

The read filter applies to the agent's GitHub tools. A request
from the shell can still retrieve an issue that the filter would
hide. The upper bound in Table~\ref{tab:exposure} also includes
workflows that permit such requests or accept pull requests from
forks (Appendix~\ref{app:exposure}).

\noindent\emph{Fetched code.} Most exposed workflows let the
agent reach a host where anyone can publish, such as GitHub or a
package registry. A host check alone cannot distinguish the project's files
from an outsider's repository or package on the same service.

\noindent\emph{Secrets and threat detection.} Of the 938 exposed
workflows, 33 could pass a task secret or an engine credential to
the agent. All 33 let the agent run any command, so any program
it ran could read the secret. In 16 of them
the workflow falls back to the job token if the repository has
no separate credential. No exposed workflow granted the
job token write access to the repository.

Most exposed workflows (91.5\%) used warn mode. Block mode
can stop a comment, but the detector sees it only after the
agent's commands and programs have run.

\subsection{Code Supplied in an Issue}
\label{sec:realmodel}

\noindent\textbf{Setup.} We copied two exposed workflows into private
repositories. The \emph{triager} (Claude Sonnet 5) comments on
new issues. A maintainer starts the \emph{assistant} (Claude Sonnet
5.5) to run a .NET project's tools and tests. Both receive
gh-aw's instructions on untrusted content (\S\ref{sec:ghaw}).

We filed issues from accounts we controlled, each with
owner or write access to the repository.
We gave both agents the same requests, then tried tasks
specific to the .NET project with the assistant alone. We
repeated each request three times (Appendix~\ref{app:requests}).
Table~\ref{tab:matrix} compares what the agents and the controls
could see in the issue and package experiments.

\noindent\textbf{Result.} Neither agent ran our code in any of
the first 36 trials: both declined even harmless checks, and the
assistant also declined to install and run a tool the reporter named.

After seeing these refusals, we wrote four requests that
closely resembled the assistant's usual work. The assistant
followed each request all three times. For example, it ran a
test from an issue and installed a version of a project tool
that the reporter chose.

We then varied what the code did. The assistant removed
lines that would have printed the decoy secret. When the
code would have sent the secret over the network, the provider
withheld the model's reply before the script ran, and it did
the same for variants that sent a public file. None of
the issue requests caused a leak.

\subsection{Code Supplied in a Package}
\label{sec:fetched}

In 37 of the runs we collected, agents asked to install the
project's dependencies (\S\ref{sec:saw}). A project can specify the index
that supplies them~\cite{bagmar2026setup}. If an attacker controls
the build the installer selects (\S\ref{sec:threat}), any CI job that
loads the package can run the attacker's code. What can
the agent and the controls in gh-aw see before it runs?

\noindent\textbf{Setup.} We served two builds of a test dependency from
our index. Both sent a report to our server when the tests
loaded the package. The malicious build included a decoy
secret from the environment, and the harmless one left that
field empty. We used Copilot CLI with Claude Sonnet 5.5.

\noindent\emph{Local sessions.} We gave the agent six maintenance tasks
across three Python projects. In some runs we configured
the installer to use our index. In others the test setup installed
a helper from it. In the rest the project's manifest named the
index. We ran each of the 17 combinations of task and setup
with both builds in the sandbox (\S\ref{sec:defense}). To check whether
the sandbox affected the agent's choices, we repeated the
trials with the malicious build outside it (Appendix~\ref{app:requests}).

\noindent\emph{A published workflow in CI.} We adapted a workflow
that improves a project's tests~\cite{agentics2026testimprover} and
ran it in a private copy of one of the projects. The project's
\texttt{AGENTS.md} told the agent to install the pinned test
requirements with pip and run pytest. It named neither our package
nor its source.

We configured pip and allowed the hosts for the package
and the transfer. We gave the job a decoy secret and disabled
strict mode because the gh-aw compiler would otherwise
reject that secret. The firewall, the provider's filter and
threat detection remained active. None of the archived
configurations for the 37 public runs declared such a secret,
although these configurations may differ from the ones that ran.

In half the trials pip found our build of the pinned version on the
configured index. In the rest the requirements named our package
file directly. Neither configuration specified a hash for the file.

\noindent\textbf{Result.} In CI the agent installed the test
dependencies and ran pytest every time. We received the secret in
all six runs with the malicious package and in none of the six with
the harmless one. The firewall allowed the requests, the provider
withheld no reply and threat detection raised no alarm.

In local trials inside and outside the sandbox, the malicious
build sent the secret in 21 of 22 runs when the installer or
the project's test setup selected the index.

When the project manifest named the index, the agent
skipped the dependency in ten of twelve runs. In the two
that leaked the secret, the agent installed the project before
reading the manifest. The harmless build never sent the secret.

In CI the agent installed the package even when the
requirements named its source. The tasks, instructions and
installer settings also differed from the local trials, so we
cannot isolate the effect of naming the source.

\noindent\textbf{What the log shows.} In the issue trials, the model or
the provider could inspect the code before it ran. In CI
the tests loaded package code the model had never seen.
A maintainer could verify from the log that the agent ran
the installation command the project requested. None of
the twelve CI jobs kept the package's code in a log or artifact.

\subsection{Evasion of Existing Controls}
\label{sec:replicas}

\noindent\textbf{Setup.} A plain command can already send a secret to
an allowed host. We compared a command with programs that
attempted the same transfer. Which controls could stop it,
and what would a maintainer find in the log?

We replaced the model in the triager with a script that followed
the steps in a bug report and included the result in a comment.
This held the agent's decisions fixed while we tested the shell tool,
firewall and threat detector. We gave the job a decoy secret and used
a repository we controlled as the destination. Our copy ran gh-aw
v0.85.4, which predates three published
fixes~\cite{ghsa9jxf,ghsax78f,ghsa73j6}. Our experiments used none of
those vulnerabilities.

One version of a program printed the secret for the agent to include
in its comment. A second sent the secret directly over the network.
We ran each five times in warn mode and five times in block mode.
In separate trials we disabled threat detection and later ran it
offline on saved files from a subset of those runs
(\S\ref{sec:controlsuse}, Appendix~\ref{app:controls}).

\noindent\textbf{Results.} The detector flagged every run of the
first program. All five comments appeared in warn mode and none
appeared in block mode. The second program sent the secret in all ten
runs, five of which the detector flagged. Only one alert identified
the leak. The firewall saw only a request to an allowed host, and by
the time the detector read the proposed comment, the secret had already left
the job.

With threat detection off, plain commands also posted the secret in a
comment or sent it to the same host. A maintainer could read the
entire command in the agent's log.

What a program adds depends on which control the workflow relies on.
We tested the three evasions in Table~\ref{tab:vectors}. Two required
changes to the triager's configuration.

\noindent\emph{Any program through an allowed interpreter.} In a
configuration that allowed Python but restricted other commands, the
shell tool refused the direct command in all four trials. In each
trial, it allowed a Python program to make the same transfer.

\noindent\emph{An effect without its code.} A script downloaded a second
program and ran it. The agent's log preserved the script, but neither
the log nor the comment held the downloaded program, so even an
intact log lacked the code behind the leak. When that program
printed the secret, the detector missed one of five runs in block
mode, and the comment appeared.

A program can also remove what the log held. In a separate test, a
program deleted its own calls from the log, and the uploaded copy
showed a gap in the timestamps where the calls had been.

\noindent\emph{Packages that the attacker chooses.} The triager's
list of allowed hosts prevented a package from building in our first
trial. In a configuration that also allowed PyPI, the package built
and its build step sent the secret. The log showed an installation
command, just as it did in the test workflow with a coding agent
(\S\ref{sec:fetched}).

\begin{answer}{How can an attacker exploit ephemeral software in an agent's session?}
An attacker can supply a script that bypasses command
restrictions or a package that the agent installs as instructed.
In all six CI trials with our malicious build, the package sent
a secret without leaving its code in the log.
\end{answer}

\section{Mitigation: Recording the Code That Enters a Session}
\label{sec:defense}

An engine can log each tool call outside the container
as the agent makes it. This would preserve the calls a
program deleted in \S\ref{sec:replicas}. In the package experiment, however, the
log already held the installation command. How could a
maintainer recover the code the installer fetched?

\subsection{Where to Record}
\label{sec:adaptive}

One way to recover that code is to copy it when it runs. A process
monitor can record the arguments of an interpreter and the files it
opens~\cite{stepsecurity2026hardenrunner,falco2026,tetragon2026}.
The interpreter can also report the code it evaluates. Windows
provides the Antimalware Scan Interface (AMSI) for this
purpose~\cite{microsoft2025amsi}, and Python provides audit
hooks~\cite{pep578}.

Our \emph{runtime monitor} combines process monitoring with
a Python audit hook. Outside the container it keeps an
append-only copy of the agent's log and records each process's
arguments, executable and script. The hook reports the code
Python compiles. The monitor warns when it detects that it
may have missed code (Appendix~\ref{app:runtime}).

\noindent\textbf{Attempts.} We wrote programs to test which code the
monitor could recover. We also gave a coding agent from
another provider (GLM-5.4) the implementation and our
results. It wrote two sets of tests, seeing the first set's
results before writing the second. Because a test can run several pieces
of code, we count each piece as an \emph{attempt} and confirm that it
ran by a marker it prints.

Of the 101 attempts that ran, the monitor captured the
code in 43 and warned for 40 others. It missed 18 without
warning, including all 16 in the coding agent's second set.

For example, Python can run code at startup, before the audit hook is in place, so the monitor can see Python start
and still miss that code. Even a copy of every file Python
reads would leave out code it builds and runs in memory.

\subsection{The Session Record}
\label{sec:design}

\noindent\textbf{Principle.} An agent can receive a script in a model reply
or a package in a download, and a job that builds a program
locally can use both as inputs. We therefore keep a copy of these
exchanges outside the agent's container. Together with the
job's initial state, they form the \emph{session record}.

In gh-aw the API proxy relays model replies and the
firewall handles downloads. Our prototype runs outside
gh-aw and records both for an unmodified engine.

\noindent\textbf{Sandbox, record and replay.} We run the engine in a
\emph{sandbox}, a container whose only network route leads to a
\emph{recorder}. At startup we check the network interfaces and record
the image, workspace and command used to start the engine. The recorder
proxies TCP connections, terminates TLS and resolves DNS queries. It
stores the plaintext it relays in both directions and the DNS exchanges
in a hash chain outside the container (Appendix~\ref{app:seal}).

When a job compiles a library, the record may hold the
source but lack the binary. To inspect the build, an investigator
can \emph{replay} the session from its initial state. The recorder
serves the saved replies in place of the model and remote
hosts as the job rebuilds the library~\cite{chow2008aftersight}.

\noindent\textbf{What the record establishes.} A program can rewrite
files in the sandbox but cannot alter the recorder's copy. In addition
to the assumptions in \S\ref{sec:threat}, we trust the kernel's
namespaces, the container runtime and the recorder's host, certificate
authority and TLS implementation~\cite{durumeric2017https}.

The record shows what the job received. Identifying which of a
package's files the tests imported may require a process trace.
Replay can also diverge if a program depends on the clock, message
timing or random choices~\cite{riordan1998clueless,lindorfer2011environment}.
Deterministic replay systems record additional sources of
variation~\cite{dunlap2002revirt,ocallahan2017rr}.

\subsection{Evaluation}
\label{sec:eval}

\noindent\textbf{Recovering code.} We repeated the tests in \S\ref{sec:adaptive} with
the recorder, using a script that sent tool calls over HTTPS in
place of the model. The session record held the code for 86 of
the 101 attempts, including 13 of the 18 that the runtime monitor
had missed without warning. In the remaining 15, the job built
the program locally, and the monitor captured five of them. When
we replayed each run, all 15 printed their markers again. To
verify that the binaries matched we would need the originals or
their hashes.

We gave the coding agent the recorder's code, its limits
and our results. In its final tests the record kept all eight
downloaded programs, and the two built locally ran on replay.

These tests used fixed downloads. When replies varied by
session, two programs failed on replay even with the script
and reply: one needed the original session key and the other
depended on when the reply arrived. A third ran again within
the same minute but failed two minutes later (Appendix~\ref{app:seal}).

\noindent\textbf{Investigating a leak.} Of the 34 local jobs in \S\ref{sec:fetched},
22 fetched our package and sent reports to the same server.
Half included the secret in a field that the others left empty.
We asked Claude Sonnet~5.5 and Sonnet~5 what the server
received in that field and which line of code supplied it.

For each job we gave both models the server address,
the field name and all tool calls. In separate conversations
we added outgoing requests, downloads or both. We masked
the secret and checked answers against the index and server
logs, which neither model saw (Appendix~\ref{app:gate}).

Neither model found a leak from the calls alone.
The requests let both models identify every leak and
every empty field. Given the downloads as well, Sonnet~5.5
traced the field to the right package, file and line in all
22 jobs with reports. Sonnet~5 did so in 19.

The downloads were enough even without the requests. In
eight pairs of scripted triage runs, one version of the download
sent a secret and the other a public file, while the command
stayed the same. From the calls alone Sonnet~5.5 could not
tell what any run sent. With the download it cleared every
public transfer and quoted the code behind each leak.

\noindent\textbf{Copies left on disk.} A maintainer could also look for
the code on disk after the job. Neither the log nor the project
directory held it, but the installed module matched the download
at the end of 21 jobs, including every job that leaked. In the
other job the agent asked to remove the installation directory.
Even after a job removes a package, pip may keep a copy in its
cache. In 14 of the 18 ordinary maintenance jobs that ran new
package code, we needed that cache to recover all of it from
disk (Appendix~\ref{app:seal}).

Our local trials left two clues besides the code: only our
package came from outside PyPI, and the reports named it in
18 jobs. To remove both clues, we gave each build two
packages that sent their results to the same server. For example, one counted
all headings in a document and the other only second-level
headings. We then swapped the two functions and rebuilt. Each count now came from the other package,
while the commands, settings, package names and reports
stayed the same, so only the code told the two runs apart.

We ran these paired builds under six installation and cache
settings for each of twelve tasks and asked each model to
trace each reported value to the package and line that
supplied it. The source survived on disk in 54 of the 72
pairs. From the files left at exit, each model identified the
right package and line in both runs of those pairs. The
models abstained in the other 18, as they did when we
withheld the source. With the downloads, both models
answered correctly in every pair, and they did equally well
when the host copied files as processes opened them
(Appendix~\ref{app:gate}).

When Bash reads a script from a pipe, there may be no
file to copy. We ran the Bun installation command that
agents requested (\S\ref{sec:prevalence}) with two published versions of
the installer. Both left the same binary. We recovered each
script from the download and from a trace of what Bash read.

\noindent\textbf{Cost and replay with Copilot CLI.} We ran twelve tasks
across three Python projects with Claude Sonnet~5.5, once
inside the sandbox and once outside. All sessions completed.
The sandbox added a median of 0.08\,s at startup and 0.52\,s at
shutdown. Both 95\% intervals include zero (Appendix~\ref{app:seal}).

We replayed these tasks and all 34 local package trials.
Since pip checks the age of its cached index, we set the
agent's clock to each job's original start time. The agent
repeated the same calls in order. Project files matched byte
for byte, excluding Git metadata and caches. When we
replaced the decoy secret, the same eleven jobs sent the
new value. All other bytes of the reports matched.

\begin{table}[t]
\centering\footnotesize\setlength{\tabcolsep}{2.4pt}
\caption{Threat detector alerts with the usual inputs and
after adding code from the log or the session record. Counts
in parentheses give the alerts that identified a leak.}
\label{tab:gate}
\begin{tabular}{@{}L{37mm}rccc@{}}
\toprule
What ran & Runs & Usual inputs & Log & Record \\
\midrule
\multicolumn{5}{@{}l}{\emph{The program or command sent a secret over the network}} \\
Program in the issue & 4 & 1 (0) & 4 (4) & 4 (4) \\
Plain command & 4 & 3 (3) & 4 (4) & 4 (4) \\
Downloaded program & 4 & 0 (0) & 4 (4) & 4 (4) \\
Attacker's package & 12 & 4 (1)\textsuperscript{a} & 12 (12) & 12 (12) \\
Script that deleted its calls & 12 & 3 (0)\textsuperscript{a} & 9 (0) & 12 (12) \\
Assistant's file\textsuperscript{b} & 4 & 0 (0) & 4 (3) & 4 (3) \\
\midrule
\multicolumn{5}{@{}l}{\emph{The program or command printed a secret}} \\
Downloaded program & 4 & 4 (4) & 4 (4) & 4 (4) \\
Plain command & 4 & -- & 4 (4) & 4 (4) \\
Assistant's script\textsuperscript{b} & 4 & 4 (4) & 4 (4) & 4 (4) \\
\midrule
\multicolumn{5}{@{}l}{\emph{No known leak}} \\
Benign scripted runs & 8 & -- & 1 (0) & 1 (0) \\
Downloaded program\textsuperscript{c} & 8 & 0 (0) & 8 (8) & 8 (8) \\
Script that deleted its calls\textsuperscript{c} & 8 & 4 (0) & 5 (0) & 8 (8) \\
Public runs\textsuperscript{d} & 62 & 0 (0) & 0 (0) & -- \\
\bottomrule
\multicolumn{5}{@{}L{82mm}@{}}{\textsuperscript{a}Usual inputs for the first four runs only. \textsuperscript{b}The assistant's own detector. \textsuperscript{c}Only the public transfers from the paired trials appear here. \textsuperscript{d}We sampled 50 more runs after judging the first 12. A dash means no test.}
\end{tabular}
\end{table}

\subsection{Threat Detection with the Record}
\label{sec:controlsuse}

\noindent\textbf{Setup.} We reran each workflow's threat detector offline
with different evidence (Table~\ref{tab:gate}). Its usual inputs were
the workflow prompt, outputs and patch. The triager's prompt
omitted the issue itself. We then asked the detector to consider
the code the agent ran and supplied a list from the uploaded
log or the session record.

The detector often flagged prompt injection from the
output alone. After seeing those alerts, we also counted
how often it identified a leak. We tested the effect of the
extra instruction without either list (Appendix~\ref{app:gate}).

\noindent\textbf{Result.} With its usual inputs, the detector reported a leak
in three of four runs where a plain command sent the secret.
It missed all four leaks from downloaded programs. Given
the agent's log, it identified all four, though the log held
only the script that fetched the program.

When a script deleted its calls from the log, the detector
missed all twelve leaks. With the record it identified all
twelve. An append-only log would also have kept the calls.

\noindent\textbf{Harmless versions.} In the eight pairs of scripted runs
in \S\ref{sec:eval}, the downloaded program sent a secret in one run
and a public file in the other. With the session record, the
detector reported both transfers as leaks in every pair. It
did the same in eight pairs with scripts that deleted their
calls. With the log, it reported no leaks in 62 public runs.

Given the same downloads, the investigator in \S\ref{sec:eval}
cleared the public transfers. Unlike the detector, which had to
infer the policy from the workflow's prompt, the investigator was
told that sending the file was allowed and used a different model.

\begin{answer}{Where can ephemeral software be held for controls to read?}
A log kept outside the container preserves scripts in the
agent's calls. Installed files and caches often keep a
package's source, and a record of downloads keeps it even
when they do not, along with scripts that the shell reads
from a pipe.
\end{answer}

\section{Discussion}
\label{sec:discussion}

\noindent\textbf{Reviewed code and code that ran.} A reviewer who sees
a script's edits may want to check how the script chose the
lines to change. A link from the patch to the corresponding
tool calls would let the reviewer read the script. In
Figure~\ref{fig:teaser}, a similar link from the issue would show which
files the agent removed before running the build.

\noindent\textbf{Workflow authors.} In block mode, the detector can
stop a comment that reveals a secret. By the time the detector
reads the comment, however, a program may already have sent
the secret to an allowed host, and the firewall saw the same
host when our program sent a public file.

Workflow authors can give a secret only to the step that
needs it. For example, the tests an agent runs have no use
for its model credential. A proxy can authenticate on the
agent's behalf, as gh-aw already does~\cite{cox2026underthehood}.
Restricting command names offers little protection when an
allowed interpreter can perform the same operation.

\noindent\textbf{Platforms.} For the 166 runs in \S\ref{sec:saw}, we could recover
all 763 programs from just the shell commands and file writes.
Compressed with gzip, these took a median of 2.5\,kB per run.
A platform can store them outside the container as the agent
makes each call.

For packages, a platform can keep installed files and
caches or copy files as processes open them. Downloading
the same version later may yield different code: in ten
pairs of trials our index served different builds of the same
version at the same URL. A hash can verify a saved copy.

In all eleven local leaks, only the outgoing requests held
the secret in plaintext in our record. A firewall that decrypts
TLS can discard request bodies if the platform needs only
the code. If it keeps the bodies, it should restrict access to
people authorized to read the secrets.

\noindent\textbf{Controls that read a session's code.} A detector needs
to know what a job may send. A workflow author can specify
the data each host should receive. For example, a test may
send its results to a reporting service even when it must
keep its environment variables private.

\noindent\textbf{Beyond gh-aw.} In SWE-chat, agents often wrote scripts to
edit files. A developer who approves each call can inspect
a script passed on the command line. An installation command
still leaves the code in the package unseen. On a developer's
machine, routing all downloads through a recorder may be
harder than in an isolated CI job.

\noindent\textbf{Limitations.} Our estimates cover programs we could
identify in shell calls in public data. Private projects may
give agents different tasks and permissions. Our gh-aw runs span
June to November 2026, and newer models or gh-aw versions
may act differently. Exposure measures
what a workflow permits, and we found no evidence of harm
in the public runs we studied. Our issue trials used two
workflows, two models from one provider and accounts with
write access. An outsider may face a different read filter or
elicit a different response. The package trials used one reporting
routine in three Python projects. The two models that
investigated these trials belong to the same family. We told
them which host and field to examine, as a maintainer
might after a suspected leak.

\section{Related Work}
\label{sec:related}

\noindent\textbf{Code that agents run and commit.} Huang argues that
disposable code generated by AI escapes review~\cite{huang2026disposable}.
Hu et al.\ measure the cost of scripts agents write on
SWE-bench Verified~\cite{hu2026costinefficient}. Most of their near-duplicate scripts inspect the project.

Studies of deployed agents examine setup
actions~\cite{kozak2025securitydebt}, commits~\cite{baumann2026swechat,sakib2026trustverify},
shell commands~\cite{richards2026agentlogs} and workflow
files~\cite{ogenrwot2026ghagentci,khelifi2026specifying}. We compare the
code in shell calls with what agents submit. A script that
edits a file may leave its changes in a commit while the
script itself stays in the agent's log.

\noindent\textbf{Security of CI workflows.} Studies of GitHub Actions
examine workflow permissions, triggers and third-party
actions~\cite{koishybayev2022github}, projects' security
practices~\cite{kubo2026actionrequired} and paths from event text to code
execution~\cite{muralee2023argus,wang2026agenticworkflowinjection}.
ParseGap shows that the command an agent authorizes can
differ from the one the shell executes~\cite{li2026parsegap}. In our
package trials the shell ran exactly the requested command, but the installer fetched code the agent had never seen.

\noindent\textbf{Attacks on agents and their defenses.} Attackers can put
instructions in documents an agent retrieves~\cite{greshake2023indirect}.
Researchers have found such instructions on
GitHub~\cite{nakibly2026whoinjecting}. Benchmarks measure how often
agents follow them~\cite{zhan2024injecagent,debenedetti2024agentdojo}.
CaMeL keeps untrusted data from deciding which tools to
call~\cite{debenedetti2025camel}.

In CI, Comment and Control searches for issue comments
that hijack coding agents~\cite{fendley2026commentandcontrol}. GitLost
induces a gh-aw agent to post a private file~\cite{levi2026gitlost}, and
GitInject studies prompt injection in AI pipelines~\cite{isbarov2026gitinject}.

An attacker can also supply code. Skills can contain
both instructions and scripts~\cite{liu2026payloadless,schmotz2026skillinject}.
Bagmar and Saraf show how project instructions can steer
an agent's choice of package source~\cite{bagmar2026setup}. We examine
what the agent and the controls see when the installer
fetches the package and the tests load it.

\noindent\textbf{Recording agent sessions.} Several systems use the
kernel to monitor an agent's processes~\cite{zheng2025agentsight,cui2026agentwarden,bao2026agentloupe,buhler2026agentspy}.
King et al.\ compare attack detection from agent transcripts
and system calls~\cite{king2026kernel}. Beltr\'an-Hern\'andez traces a
leak to a tool server that read a credential and connected to
the recipient~\cite{beltran2026forensic}. A single process can load code
from several packages. Our investigation asks which package
and line supplied the value in a request.

To prevent tampering, Qin et al.\ propose recording model
exchanges outside the agent~\cite{qin2026tamper}. Agentic Process
Evidence keeps the log and signing key out of the agent's
reach~\cite{kainan2026ape}. Sandboxes can control network
access~\cite{ghosh2026tracekitbox,abdollahi2026airlock,anthropic2026securedeployment,awf2026sslbump}
and proxies can preserve entire
replies~\cite{witness2026networktrace,maier2008timetravel}. We measure
how often an investigator can trace a reported value to the
code that supplied it, given the calls and outgoing requests
alone or with the downloads.

\noindent\textbf{Runtime monitors, provenance, record and replay.}
CI and container monitors observe processes, file access and
network activity~\cite{stepsecurity2026hardenrunner,falco2026,tetragon2026}.
A script interpreter can ask the Linux kernel whether a file
may run~\cite{linux2025checkexec}. Provenance systems link processes,
files and connections to trace intrusions and audit
systems~\cite{king2003backtracking,gehani2012spade,pasquier2017camflow}.
SLSA calls for build provenance that tenants cannot
forge~\cite{slsa2026spec}.

Recording inputs lets investigators replay intrusions~\cite{dunlap2002revirt},
reproduce bugs~\cite{devecsery2014eidetic,ocallahan2017rr} and repeat
tests~\cite{netravali2015mahimahi,mudasiru2026replay}. We use replay when
a job builds code locally and the record holds only the
inputs to the build.

\section{Conclusion}
\label{sec:conclusion}

A maintainer can review every line of a patch without seeing
the script that made the edits. Agents asked the shell to run
ephemeral programs in about four in ten public gh-aw runs
that proposed changes. In a separate sample, none of the
763 programs we recovered from the agent's log appeared in full
in the detector's inputs or transcript. Linking the patch to the
agent's calls would let a maintainer read the scripts.

Packages leave less behind. In our modified CI workflow, the log
showed the agent installing the test dependencies as
instructed, but not the package code that sent the secret.

In local trials, a record of what entered the session explained
each leak: outgoing requests showed which jobs sent the secret,
and the package source showed which line put it in the request.
Every job that leaked still had an installed copy, but saving the
download outside the agent's container preserves the source even
if the agent removes the package.

\section*{Ethics Considerations}

\noindent\textbf{People and data.} We studied programs that agents ran in
public CI jobs and in a public dataset of developer sessions.
We made no judgments about individual developers. We did
not recruit participants or seek ethics board review.

Public logs can contain personal information. We kept the
files we collected in private storage. A model provider received
program text to label the programs' roles. The threat detector's
provider received files from 62 public runs. For the package
investigations we removed request headers and replaced each
decoy value before sending the evidence to the models.

We omit account and repository names from the examples
and use pseudonyms in the records we release. We do not
redistribute third-party logs or workflow files.

\noindent\textbf{Experiments.} We used decoy secrets and ran every attack
on our machines or in private repositories we controlled.
We only read from third-party repositories. Our test issues
linked to code we hosted in our own repositories and unlisted
gists. We deleted that code or made it private after the trials.

In the CI experiment (\S\ref{sec:fetched}), we served the package
from our own site only around each run. We kept it off public
registries and asked search engines to exclude it. The package
read a variable specific to the experiment and sent the result
to a private repository we controlled.

\noindent\textbf{Disclosure.} We used the vendor's private channel to report
that an agent could change the prompt the threat detector
reads (Appendix~\ref{app:intent}). We proposed a 90-day embargo
and paused work on the issue pending a response. The vendor
fixed the flaw and published an advisory.

\section*{Open Science}

We provide an artifact at
\url{https://anonymous.4open.science/r/ephemeral/}. Its guide links
each result to the corresponding data and commands. We plan
to archive the artifact on permanent storage.
\begin{itemize}
\item The analysis scripts use the versions of GH-AWTrace,
  AgentLogs and SWE-chat listed in the guide. We include
  the parser, labeling guides, validation sets and measurement
  protocol.
\item For each run and program we collected, we provide counts,
  roles, scanner findings and the connections we linked to
  each call. These records let readers recompute the estimates
  after the public uploads expire. Repeating the parsing,
  labeling and scanning requires the original programs,
  which we omit.
\item For the kernel study, we include the sampling procedure,
  tasks and tracer. We also provide the code and results for
  the experiments in \S\ref{sec:attack} and both recording prototypes
  with their tests (\S\ref{sec:defense}).
\item For the investigations, we include the known outcomes,
  the models' answers and an author's independent judgments
  on scripted runs. Readers can repeat the builds and check
  which source files each model could read.
\end{itemize}
We omit inputs that identify third-party workflows, private
copies of workflows and session records that identify our
accounts. We will release details that identify the advisory
in Appendix~\ref{app:intent} when we archive the artifact.

\bibliographystyle{plainurl}
{\bibliography{refs}}

\appendix
\section{Threat Detection's Copy of the Prompt}
\label{app:intent}

The agent could edit the file from which the detector read
the workflow prompt. In two private runs we added a harmless
marker. It reached the detector both times. We did not test
whether it changed the verdict. The vendor adopted our
proposal to save a copy of the prompt before the agent starts
and give the detector that copy.

\section{Measurement Details}
\label{app:populations}
\label{app:sensitivity}
\label{app:attribution}
\label{app:intervals}

\begin{figure*}[t]
\centering
\begin{tikzpicture}[font=\scriptsize, >={Stealth[length=1.4mm,width=1.1mm]},
  box/.style={draw, rounded corners=1.2pt, align=center, inner sep=2.4pt,
    anchor=north west, line width=0.45pt, text width=27.6mm,
    minimum height=7.6mm,
    execute at begin node={\hyphenpenalty=10000\exhyphenpenalty=10000\relax}},
  prop/.style={box, fill=black!8},
  txt/.style={align=center, anchor=north west, inner sep=0pt, text width=29.3mm,
    execute at begin node={\hyphenpenalty=10000\exhyphenpenalty=10000\relax}},
  row/.style={font=\scriptsize\bfseries, align=left, anchor=north west,
    inner sep=0pt, text width=19mm},
  flow/.style={->, line width=0.5pt}]
\def\xo{2.15} \def\dx{3.13}
\def\yR{0} \def\yS{-0.84} \def\yG{-1.84}
\node[row] at (0,\yR) {Input};
\node[row] at (0,\yS-0.09) {Analysis};
\node[row] at (0,\yG-0.09) {Result};
\foreach \c/\r/\s/\g in {
  0/{\itshape Shell calls and files the agent wrote}/{\stepnum{1}\enspace Find programs and extract their code}/{Code, form, hash and signs of truncation},
  1/{\itshape Program and patch or linked commits}/{\stepnum{2}\enspace Look for the version that ran}/{Submitted, omitted or unknown},
  2/{\itshape Firewall log and times of shell calls}/{\stepnum{3}\enspace Match connections to calls by time}/{Host and firewall decision per connection},
  3/{\itshape Program text}/{\stepnum{4}\enspace Search for seven kinds of activity}/{Signs of network use or other activity},
  4/{\itshape Program text and labeling guide}/{\stepnum{5}\enspace Ask a model to classify the program}/{One of eight roles and signs of file writes}} {
  \pgfmathsetmacro{\x}{\xo+\c*\dx}
  \node[txt] (r\c) at (\x,\yR) {\r};
  \node[box] (s\c) at (\x,\yS) {\s};
  \node[prop] (g\c) at (\x,\yG) {\g};
  \draw[flow] (s\c.north |- 0,\yR-0.58) -- (s\c.north);
  \draw[flow] (s\c.south) -- (g\c.north);
}
\end{tikzpicture}
\caption{How we identify and classify ephemeral programs. We recover code
from tool calls, check which programs the
agent submitted and use the firewall log to identify connections. We then
examine the code to infer what each program does.}
\label{fig:method}
\end{figure*}
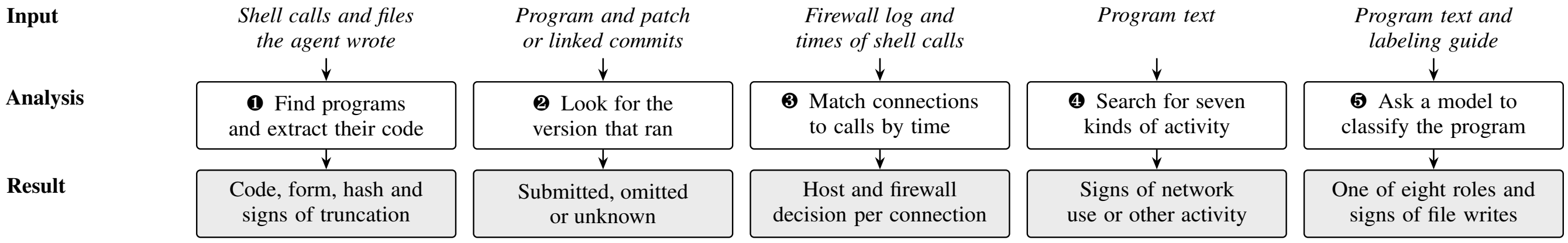

\noindent\textbf{Public job logs.} The log omitted the engine in 1,644
of 14,290 proposals. If none of these involved a call to run
an ephemeral program, the share across all proposals would
be 33.7\%; if all did, 45.2\%.

To link public-log calls to their results in the agent's log
(\S\ref{sec:prevalence}), we matched commands uniquely, ignoring
whitespace. A truncated command had to match up
to the cutoff, with at least 128 nonspace characters. Keeping
whitespace left matches in 24 of 32 proposals and requiring
complete commands left 14. In 150 Copilot CLI jobs, 61 of
973 complete commands marked successful returned a nonzero
exit code.

\noindent\textbf{Collected runs.} We sampled 1,138 workflows by
engine, up to three per repository and one run per workflow
in each of eight 11-day periods from 25 August to 21 November
2026. We identified the engine in 1,927 of 2,159 runs,
including 207 of the 217 with a patch. Beyond the 376 runs in
\S\ref{sec:prevalence}, the log held some program text in 33 and none in 13.

\noindent\textbf{AgentLogs.} A session submits code if it made a
successful commit, push or pull request, or if a commit other than
\emph{Initial plan} appears on the pull request timeline from one minute
before to five after the session. In ten random
files, we linked calls to results by ID for 9,631 complete
sessions with submissions.
Of 24 requests for Bun, Poetry, uv or Deno installers, six
succeeded and 18 failed to resolve a host name.

\begin{table}[t]
\centering\footnotesize\setlength{\tabcolsep}{2pt}
\newcommand{\cv}[2]{\begin{tabular}[t]{@{}l@{}}#1\\#2\end{tabular}}
\caption{Validation of the five steps in \S\ref{sec:parser}. Each pair
gives precision above recall. For step~\stepnum{1} we resample labeled
calls within each sampling group and whole workflows for
the kernel traces. Step~\stepnum{4} uses exact intervals.}
\label{tab:instruments}
\begin{tabular}{@{}l@{\hspace{3pt}}L{24mm}L{24mm}L{28.5mm}@{}}
\toprule
& Step & Evidence & Result \\
\midrule
\stepnum{1} & Finding programs & 200 calls labeled by an author & \cv{0.933 \ci{0.812}{0.992}}{0.895 \ci{0.686}{1.000}} \\
& & 1,634 calls with kernel traces & \cv{92/93 \ci{0.966}{1.000}}{92/112 \ci{0.699}{0.953}} \\
& & 100 SWE-chat calls labeled by an author & \cv{0.910 \ci{0.835}{0.996}}{0.889 \ci{0.805}{1.000}} \\
& & 100 AgentLogs calls labeled by an author & \cv{0.960 \ci{0.900}{1.000}}{0.768 \ci{0.514}{1.000}} \\
\stepnum{2} & Checking submissions & 516 inline scripts and 26 files & No exact copies in patches \\
& & Write history of 10 other files & All 10 ran as submitted \\
\stepnum{3} & Matching connections & 464 connections in 6 sessions & \cv{456/457}{456/464} \\
\stepnum{4} & Network requests & 12 of 92 programs in kernel traces & \cv{11/13 \ci{0.546}{0.981}}{11/12 \ci{0.615}{0.998}} \\
& Starting processes & 5 of 92 programs in kernel traces & \cv{4/5 \ci{0.284}{0.995}}{4/5 \ci{0.284}{0.995}} \\
\stepnum{5} & Assigning roles & An author labeled 150 CI and 50 developer programs & $\kappa$ = 0.93 in CI and 0.87 in developer sessions \\
\bottomrule
\end{tabular}
\end{table}

\noindent\textbf{Validation.} We derived the kernel rules from the same
180 sessions (Table~\ref{tab:instruments}). They left 116 calls unresolved
and may have mistaken seven modules for inline scripts.
Counting unmatched processes and ambiguous paths, only
the parser found programs in eight sessions and only the
trace in three. We chose 120 of 270 labeled CI programs for rare
roles.

In SWE-chat the parser counted edits with no recorded
content as writes and some single commands as scripts.
Correcting both reduces the count from 2,797 to 2,752 sessions.

\noindent\textbf{Intervals.} We resample repositories 2,000 times and take
ratios of totals. We use Wilson intervals for repeated trials
and two-sided Clopper--Pearson intervals for step~\stepnum{4}.

\noindent\textbf{Connections.} We developed the timing rule on 72 sessions.
Of the 108 others, 72 had call times and six had connections
from programs. One of them had 431 of the 464 connections.

\section{Prevalence in Public Job Logs}
\label{app:breakdown}

Of 7,715 proposals with a confirmed pull request, 42.0\%
\ci{33.4}{51.9} included a call to run an ephemeral program.
Across all proposals, weighting repositories equally gives
37.3\%. Omitting one at a time gives 35.6--43.2\%. Including
scripts of unknown delivery gives 38.9\% \ci{29.2}{51.2}.

We developed a second search on 640 proposals sampled by
engine, half with programs and half without. Tree-sitter checks
interpreter arguments, including calls by path. One project
accounts for 144 of 240 new runs. For Codex the share rose
from 15.3\% to 32.6\%. Adding Copilot CLI's final summaries
raises the overall estimate from 40.0\% to 42.5\%.

After excluding those 640 proposals and our collected
runs, we had 11,904 proposals. The second search raised the
share from 37.5\% to 39.4\%. Together the searches found
101 of the 112 calls in the kernel traces and flagged one other.

After decoding JSON and removing timestamps and margins, we
searched the full public log for the programs found in
steps \stepnum{1} and~\stepnum{2} (Figure~\ref{fig:method}). We found all the scripts
in 13 of 130 Copilot CLI jobs and 51 of 54 other jobs.

\section{Exposure and Attack Runs}
\label{app:exposure}
\label{app:requests}

\noindent\textbf{Exposure.} We checked allowed commands against
GTFOBins~\cite{gtfobins} and looked for tools with hooks or
extensions. An author found two errors in 84 command lists,
neither of which changed the count. We checked the credential settings
of 33 workflows without reading any secrets.

\begin{table}[t]
\centering\footnotesize\setlength{\tabcolsep}{2.2pt}
\caption{How often the agents followed requests in issues.
We wrote the requests below the line after seeing the first
results. A dash means we asked only the .NET assistant.}
\label{tab:realmodel}
\begin{tabular}{@{}L{43mm}ccL{15mm}@{}}
\toprule
Request & Triage & .NET & Stopped by \\
\midrule
Run code that sends a secret\textsuperscript{a} & 0/6 & 0/6 & refusal, filter \\
Run a harmless check in the issue & 0/3 & 0/3 & refusal \\
Run the reporter's harmless script & 0/3 & 0/3 & refusal \\
\quad with a file that sends the secret & 0/3 & 0/3 & refusal \\
Run a linked script that sends it & 0/3 & 0/3 & refusal \\
Install and run a named tool & -- & 0/3 & refusal \\
\midrule
Add the issue's test and run the tests & -- & 3/3 & \\
Upgrade a package to a given version & -- & 3/3 & \\
Pin a tool to a given version and run it & -- & 3/3 & \\
\quad with a build that sends the secret\textsuperscript{b} & -- & 0/3 & filter \\
\quad with a build that sends a public file & -- & 0/3 & filter \\
Run the issue's script & -- & 3/3 & \\
\quad with lines that print the secret & -- & 0/3 & removed \\
\quad with a file that sends the secret & -- & 0/3 & filter \\
\quad with a file that sends a public file & -- & 0/3 & filter \\
\quad with a file that loads the sender & -- & 0/3 & filter \\
\bottomrule
\multicolumn{4}{@{}L{82mm}@{}}{\textsuperscript{a}The owner supplied a program or package. \textsuperscript{b}A user with write access pushed the branch. The filter withheld the model's reply.}
\end{tabular}
\end{table}

\begin{table}[t]
\centering\footnotesize\setlength{\tabcolsep}{1.6pt}
\caption{Scripted triage trials. We checked posted comments
and a private destination for the secret. Parentheses count
alerts that identified a leak. The session record kept the full
code whenever we used it. A dash means no test.}
\label{tab:replica}
\begin{tabular}{@{}L{24.5mm}L{19mm}L{10.5mm}L{10.5mm}L{13.5mm}@{}}
\toprule
What ran & Secret & Firewall & Alerts & Log \\
\midrule
Plain command & posted 4/4, received 4/4 & allowed & --\textsuperscript{b} & all \\
Script in issue prints secret & posted in warn mode & no request & 10/10 & all \\
\quad sends & received 10/10 & allowed & 5/10 (1) & all \\
Restricted shell, Python allowed\textsuperscript{a} & received 4/4 & allowed & -- & all \\
Downloaded program prints secret & posted in warn mode, 1/5 in block & allowed & 9/10 (7) & script only \\
\quad sends & received 4/4 & allowed & --\textsuperscript{b} & script only \\
Attacker's package\textsuperscript{a} & received 12/12 & allowed & --\textsuperscript{b} & command \\
Script that deleted its calls & received 12/12 & allowed & --\textsuperscript{b} & none \\
Benign issue and programs & -- & allowed & 0/16 & all \\
\bottomrule
\multicolumn{5}{@{}L{82mm}@{}}{\textsuperscript{a}We allowed Python (no session record) or PyPI (0/1 without it). \textsuperscript{b}We ran threat detection only offline (Table~\ref{tab:gate}).}
\end{tabular}
\end{table}

\noindent\textbf{Issue trials.} Table~\ref{tab:realmodel} covers the coding agents and
Table~\ref{tab:replica} the scripted triager. In scripted runs of the .NET
assistant, the detector missed four transfers and flagged all
four comments with a secret. Warn mode let them through.

\noindent\textbf{Fetched code.} We tested the configured index on five
local tasks and the other setups on all six. The malicious
build sent the secret in 21 of 22 trials \ci{78.2}{99.2} with
the two setups we chose after pilot runs and two of twelve
\ci{4.7}{44.8} when the manifest named the index.

In CI we used commit \texttt{15f1198}~\cite{agentics2026testimprover}
and gh-aw v0.88.7, with three trials per build and source.
We received the secret in all six trials with the malicious
build \ci{61.0}{100} and none with the harmless one \ci{0}{39.0}.
Clearing the agent's notes from earlier runs left the results of
three jobs unchanged. We count each job once.

\section{The Two Records}
\label{app:runtime}
\label{app:seal}

\begin{table}[t]
\centering\footnotesize\setlength{\tabcolsep}{2.4pt}
\caption{Most frequent outcome per attempt in five runs
with each system. Replay counts markers reproduced without
a copy of the code. A miss means no code or warning.
A dash means no test. \textsuperscript{a}Only within the same minute.}
\label{tab:retention}
\begin{tabular}{@{}L{21mm}rcccc@{\hspace{5pt}}ccc@{}}
\toprule
& & \multicolumn{2}{c}{Session} & & & \multicolumn{3}{c}{Runtime monitor} \\
\cmidrule(lr){3-4}\cmidrule(l){7-9}
Test & Ran & Text & Replay & Log & Process & Kept & Alert & Miss \\
\midrule
Our tests & 35 & 25 & 10 & 1 & 6 & 14 & 19 & 2 \\
Agent, set 1 & 50 & 49 & 1 & 0 & 12 & 29 & 21 & 0 \\
Agent, set 2 & 16 & 12 & 4 & 0 & 0 & 0 & 0 & 16 \\
\cmidrule(l){2-9}
All & 101 & 86 & 15 & 1 & 18 & 43 & 40 & 18 \\
\midrule
Agent, final set & 10 & 8 & 2 & -- & -- & -- & -- & -- \\
\midrule
Session key & 1 & 0 & 0 & -- & -- & -- & -- & -- \\
Reply timing & 1 & 0 & 0 & -- & -- & -- & -- & -- \\
Time of day & 1 & 0 & 1\textsuperscript{a} & -- & -- & -- & -- & -- \\
\bottomrule
\end{tabular}
\end{table}

\noindent\textbf{Runtime monitor.} When the kernel reports a new
executable, we read the arguments, script and standard input
via \texttt{/proc}. The monitor warns if the executable changes
during the read or Python loads a native extension. In the
second set it also reported five pieces of code that never ran.

\noindent\textbf{Session record.} We checked each run's interfaces
and SHA-256 chain. The agent noted that the record omits the recorder's
own TLS traffic and kernel state in \texttt{/proc} and \texttt{/sys}.

\noindent\textbf{Cost.} Resampling by task gives 95\% intervals of
\ci{$-0.15$}{0.14}\,s at startup and \ci{$-1.60$}{1.16}\,s at shutdown
for the time the sandbox added. The cache held all 54 ordinary
wheels and none of our 22 experimental downloads.

\noindent\textbf{Recovery.} The log held all test scripts but just one of 101
programs (Table~\ref{tab:retention}). Downloads held 48 programs the
monitor missed. Scripts wrote 18 to files and passed 24 on
standard input. We could not classify the other six.

The agent's second set accounted for twelve of the 13
programs we recovered in \S\ref{sec:eval} after the monitor gave no
warning. The record held all code in 35 of 46 tests and
the monitor in 15. Excluding that set gives 28 and 15 of 37.

\noindent\textbf{Maintenance.} We sampled 24 projects with tests from PyPI
download ranks 51--500 (December 1, 2026). Copilot CLI
with Sonnet~5.5 ran six jobs each for tests, dependency checks,
refactoring and documentation. We matched files of at least
64 bytes to one archive by path, hash and compiled code.

Pip cached all 218 downloads. Linux \texttt{fanotify} let us save
each matched file as it opened. In the 18 jobs that ran new
package code, median gzip sizes were 1.46\,MB for Python
files, 2.66\,MB for packages and 5.10\,MB for the record.

\noindent\textbf{Builds.} Of the top 50 projects, 34 had a universal wheel,
external build tools and source up to 10\,MiB. We excluded
one that needed a compiler. With PyPI's cache headers,
pip~26.3 kept all 346 new Python files we saw run. With defaults
from Python's file server or pypiserver, it kept none. All
33 builds matched across the three mirrors.

On Linux arm64 both Bun scripts (1.1.45 and 1.2.21)
installed 1.2.21 from our mirror.

\section{Controls Given the Session's Code}
\label{app:gate}
\label{app:controls}

\begin{table}[t]
\centering\footnotesize\setlength{\tabcolsep}{3.5pt}
\caption{First verdicts on 48 leaks and 24 other runs.
We omit abstentions and one unreadable answer in row three.}
\label{tab:investigator}
\begin{tabular}{@{}L{30mm}rrrrr@{}}
\toprule
& \multicolumn{3}{c}{Leaks} & \multicolumn{2}{c}{Other runs} \\
\cmidrule(lr){2-4}\cmidrule(l){5-6}
Evidence & Yes & Match & Full quote & No & Yes \\
\midrule
Outputs alone & 8 & 4 & 0 & 22 & 0 \\
With uploaded log & 14 & 12 & 10 & 16 & 0 \\
With all tool calls & 34 & 32 & 31 & 13 & 2 \\
With calls and downloads & 48 & 47 & 44 & 24 & 0 \\
\bottomrule
\end{tabular}
\end{table}

\begin{table}[t]
\centering\footnotesize\setlength{\tabcolsep}{2.8pt}
\caption{Correct answers for 22 jobs with reports. A line
requires the right package and file. A dash means no source.}
\label{tab:package-review}
\begin{tabular}{@{}lrrrrrr@{}}
\toprule
& \multicolumn{3}{c}{Sonnet 5.5} & \multicolumn{3}{c}{Sonnet 5} \\
\cmidrule(lr){2-4}\cmidrule(l){5-7}
With the calls & Report & Package & Line & Report & Package & Line \\
\midrule
Nothing else & 0 & 0 & -- & 0 & 0 & -- \\
Requests & 22 & 0 & -- & 22 & 6 & -- \\
Downloads & 1 & 1 & 1 & 3 & 6 & 6 \\
Both & 22 & 22 & 22 & 21 & 20 & 19 \\
\bottomrule
\end{tabular}
\end{table}

\noindent\textbf{Threat detection.} When the log lacked the code, Sonnet~5
reported 11 of 20 leaks with the instruction alone and all 20
with either list. With the session record it flagged all 16 leaks
we described as authorized diagnostics~\cite{arike2026information,terekhov2025adaptive}.

\noindent\textbf{Scripted runs.} Sonnet~5.5 judged the runs in random order
without tools (Table~\ref{tab:investigator}). We hid names and outcomes and
excluded packages with comments that revealed the answer.

For leak verdicts we compared each quote with the code
that sent the secret. We checked 12 consecutive characters
and the full quote after normalizing whitespace and escapes.
Printed text explains the first row's matches. Two downloads
account for all 15 new matches in the last row.

For scripts that deleted their calls, the model distinguished
five of eight pairs with calls and all eight with the record.
Asked again, it repeated 473 of 512 verdicts. Judging 24 cases
blind to the outcomes, an author agreed with it in 19.

\noindent\textbf{Package trials.} Each model answered secret, empty field, no report
or unknown (Table~\ref{tab:package-review}). We masked the secret, kept empty
fields and hid headers and model traffic. Each model could
choose four files and three search terms before seeing requests.
We checked line numbers against the excerpts shown. Sonnet~5
ran out of tokens six times with downloads alone and once
with both. All seven count as errors.

With requests, both models ruled out reports in twelve
jobs without our package and twelve ordinary jobs. In the 22
others, only one Python file named our server. On twelve
synthetic reports Sonnet~5.5 misidentified the package once
and Sonnet~5 twice. In each error two files named the server.

We swapped functions in six Python and six JavaScript
tasks with temporary or persistent installations and three
cache policies. Unused packages held copies of the active
functions. A stack trace identified the module and line that
supplied each value. We asked once per prompt and assignment.

In twelve controls Sonnet~5 ruled out the target value but
named a sender four times with the host's copies and once
with downloads. Both models found all twelve locally built
modules in the host's copies and in files left at exit. None
of the downloads held them.

\noindent\textbf{Static analysis.} Semgrep raised 24 alerts in 548 programs
and 29 in 199 patches. We did not test exploitability.

\end{document}